\documentclass[sigconf,nonacm]{acmart}

\usepackage[T1]{fontenc}
\usepackage{bm}
\usepackage{mathtools}
\usepackage{multirow}
\usepackage{subcaption}
\usepackage[table]{xcolor}

\usepackage{booktabs}

\usepackage{tikz}
\usetikzlibrary{arrows.meta, positioning}
\usepackage{pgfplots}
\usepgfplotslibrary{fillbetween}
\usepgfplotslibrary{groupplots}
\pgfplotsset{compat=1.18}
\usetikzlibrary{calc,decorations.pathmorphing,arrows.meta}
\usepgfplotslibrary{groupplots}

\definecolor{plotBlue}{HTML}{3B75AF}
\definecolor{plotOrange}{HTML}{C9872A}
\definecolor{plotGreen}{HTML}{4F9674}
\definecolor{plotRed}{HTML}{B85C4A}
\definecolor{plotPurple}{HTML}{9A6E9F}
\definecolor{plotCyan}{HTML}{4F9EAF}
\definecolor{plotGray}{HTML}{6B6B6B}
\definecolor{plotYellow}{HTML}{C9A227}

 \colorlet{heatyellow}{yellow!22!white}

\colorlet{heatred}{plotRed!45}
\colorlet{heatgreen}{plotGreen!45}

\newcommand{\heatcell}[3]{%
    \pgfmathsetmacro{\heatpercent}{max(0,min(100,100*(#1-#2)/(#3-#2)))}%
    \ifdim\heatpercent pt<50pt
        \pgfmathsetmacro{\heatshade}{max(0,min(100,100-2*\heatpercent))}%
        \edef\heatcolor{heatred!\heatshade!heatyellow}%
    \else
        \pgfmathsetmacro{\heatshade}{max(0,min(100,2*(\heatpercent-50)))}%
        \edef\heatcolor{heatgreen!\heatshade!heatyellow}%
    \fi
    \expandafter\cellcolor\expandafter{\heatcolor}%
}

\newcommand{\revheatcell}[3]{%
    \pgfmathsetmacro{\heatpercent}{max(0,min(100,100*(#1-#2)/(#3-#2)))}%
    \ifdim\heatpercent pt<50pt
        \pgfmathsetmacro{\heatshade}{max(0,min(100,100-2*\heatpercent))}%
        \edef\heatcolor{heatgreen!\heatshade!heatyellow}%
    \else
        \pgfmathsetmacro{\heatshade}{max(0,min(100,2*(\heatpercent-50)))}%
        \edef\heatcolor{heatred!\heatshade!heatyellow}%
    \fi
    \expandafter\cellcolor\expandafter{\heatcolor}%
}

\newtheorem{rlem}{Lemma}
\newenvironment{replemma}[1]
  {\renewcommand\therlem{\ref*{#1}}\rlem}
  {\endrlem}

\begin{document}

\title{Beyond Voting Blocs: Clone-Invariant Metric Entropy for DAO Decentralization}

\author{Damien Berriaud}
\authornote{Both authors contributed equally to this research.}
\email{dberriaud@ethz.ch}
\orcid{0009-0002-0450-0339}
\affiliation{%
  \institution{ETH Z\"urich}
  \city{Z\"urich}
  \country{Switzerland}
}

\author{Sven Bruhin}
\authornotemark[1]
\email{svbruhin@ethz.ch}
\orcid{0009-0009-3449-3935}
\affiliation{%
  \institution{ETH Z\"urich}
  \city{Z\"urich}
  \country{Switzerland}
}

\author{Roger Wattenhofer}
\email{wattenhofer@ethz.ch}
\orcid{0000-0002-6339-3134}
\affiliation{%
  \institution{ETH Z\"urich}
  \city{Z\"urich}
  \country{Switzerland}
}




\renewcommand{\shortauthors}{Berriaud et al.}

\begin{abstract}

Measuring decentralization in Decentralized Autonomous Organizations (DAOs), the governance bodies of the decentralized Web (Web3), is fundamentally challenged by pseudonymity: concentrated voting power can be hidden across many coordinated addresses.
Recent work introduced the Voting-Bloc Entropy (VBE) framework to address this exact problem, but we show that it suffers from multiple theoretical, implementation, and methodological shortcomings.
Rather than relying on brittle partition-based voting blocs, we shift the paradigm of DAO decentralization measurement to a continuous metric entropy framework.
We formalize two desiderata for a manipulation-resistant decentralization measure---invariance to perfect clones, which neutralizes Sybil splitting, and Lipschitz continuity, which bounds the impact of indifference diversification attacks, where an attacker simulates organic disagreement across proposals it does not value---and identify a classical entropy functional satisfying both.
Crucially, our framework introduces a principled embedding method that incorporates eligible voting power to ensure that systemic apathy is reflected in the decentralization score.
On a dataset spanning six major DAOs, we verify empirically that the measure behaves as expected under controlled perturbations---Sybil splitting, apathy, herding, and indifference diversification.
 Overall, our experiments show that the proposed measure is substantially more robust than prior alternatives, providing a principled tool to hold Web3 governance accountable to its decentralization claims.

\end{abstract}

\ccsdesc[500]{Security and privacy~Economics of security and privacy}
\ccsdesc[300]{Information systems~World Wide Web}
\ccsdesc[500]{Applied computing~Economics}
\ccsdesc[100]{Mathematics of computing~Information theory}

\keywords{Decentralized Autonomous Organization, Decentralization Measure,  Sybil-proof, Metric Entropy }

\maketitle

\section{Introduction}

Decentralization is the founding promise of the decentralized Web (Web3): rather than being run by a single operator, its platforms are meant to be governed by their communities through Decentralized Autonomous Organizations (DAOs). Consider such a DAO---say, the one governing the Ethereum Name Service (ENS), Web3's decentralized counterpart to DNS---where a critical vote is called, drawing participation from thousands of distinct cryptographic addresses. At first glance, governance appears remarkably democratic: no single address holds a dominant share of voting power, and the token distribution looks beautifully dispersed. Yet, this decentralized surface may well be an illusion. Behind the scenes, a single whale could have seamlessly split their capital across hundreds of Sybil addresses all voting in unison, while a massive pool of eligible voting power might sit entirely dormant. When measured by address counts or static token balances alone, the DAO would still project an image of robust decentralization, even if the effective decision-making power remained in a single shadowy hand.

The consequences may be severe. Besides Web infrastructure, DAOs steer some of the largest platforms of the decentralized Web: Arbitrum's DAO governs a major Ethereum scaling network and its treasury, while Uniswap, Aave, and Compound govern DeFi protocols collectively handling billions of dollars~\cite{han_dao_2023}. Attackers routinely exploit such governance through dark token accumulation, bribery, and proposal obfuscation~\cite{feichtinger_sok_2024}. Decentralization claims also carry growing regulatory weight, with the EU's Markets in Crypto-Assets Regulation excluding services provided in a fully decentralized manner from its scope~\cite{eu_mica_2023}.
Mistaking a shadow monopoly for a healthy democracy is thus not a momentary hiccup: it undermines both the security of Web3 platforms and the accountability of their decentralization claims.

Quantifying true decentralization in a pseudonymous environment like this one, however, is fundamentally hard. Much like fake accounts distort online reviews, polls, and social networks across the Web~\cite{yang_anatomy_2024,elmas_ephemeral_2021}, Sybil addresses let a single actor masquerade as a crowd---with the difference that, in DAOs, the distorted outcome is directly enforced on-chain. A first, natural attempt is to measure inequality directly over addresses and token balances. This attempt is provably doomed: Yaish et al.~\cite{yaish_inequality_2026} show that no meaningful such measure can resist an actor simply splitting their tokens across multiple addresses---precisely the maneuver our hypothetical whale would exploit.

A second, more recent attempt sidesteps this by looking past addresses entirely: rather than measuring \emph{who} owns tokens, Voting-Bloc Entropy (VBE)~\cite{fabrega_voting-bloc_2025} measures \emph{how addresses behave}, clustering them by voting pattern before computing entropy over the resulting groups---the intuition being that Sybils controlled by the same whale, all voting in concordance, will naturally cluster together regardless of how many addresses they are split across. It is an elegant fix, yet an incomplete one.
By construction, addresses that never vote have no behavior to cluster on, so the dormant pool in our example---arguably the largest source of latent centralization---remains entirely invisible to the measure.
The clustering step itself is also a liability rather than a safeguard: forcing addresses into rigid, discrete groups introduces its own source of noise, and, as we show, may not even offer the guarantee against Sybil splitting it is meant to provide when chosen without care.
Moreover, these hard partition boundaries offer no guarantees against a more insidious threat: since apathy is rampant, an attacker can manufacture artificial disagreement across their Sybils on proposals they do not care about---an \emph{indifference diversification attack} that inflates apparent decentralization at will.

\paragraph{Contributions.}
To move past this illusion, this paper shifts DAO decentralization measurement to a continuous metric entropy framework that withstands strategic manipulation by token holders. Our contributions are fourfold.
First, we identify theoretical, implementation, and methodological gaps in VBE~\cite{fabrega_voting-bloc_2025}, and show that correcting its methodology invalidates its two-round validation strategy (Section~\ref{sec:VBE_lim}).
Second, we formalize two desiderata for a manipulation-resistant decentralization measure---invariance to perfect clones, neutralizing Sybil splitting, and Lipschitz continuity, bounding the impact of indifference diversification---and identify a classical metric entropy functional, Leinster entropy $L_\alpha$, satisfying both (Section~\ref{sec:methodology}).
Third, we introduce an address embedding that explicitly accounts for dormant eligible voting power, alongside a new dataset and estimation strategy for eligible token supplies 
across six major DAOs, spanning DeFi protocols and Web3 infrastructure such as ENS and Arbitrum 
(Sections~\ref{sec:methodology} and~\ref{sec:dataset}).
Finally, we propose a controlled perturbation framework and show empirically that $L_\alpha$ is markedly more robust to both Sybil splitting and indifference diversification than existing baselines (Section~\ref{sec:experiments}).

\section{Related Work}

\paragraph{DAO Governance Vulnerabilities and Address-Centric Metrics.}
DAOs govern billions of dollars in capital, yet their decision-making structures remain highly susceptible to manipulation~\cite{han_dao_2023}. Extensive  studies and empirical analyses have documented widespread vulnerabilities in DeFi governance, ranging from voting Sybil attacks and proposal front-running to malicious protocol takeovers, as well as pervasive centralization of voting power among small coalitions of large holders or core contributors~\cite{feichtinger_sok_2024, ma_comprehensive_2024, ovezik_sok_2024, feichtinger_hidden_2023, messias_understanding_2025, clark_governance_2025}. To quantify the resilience of these systems, early literature relied on traditional inequality measures, such as the Gini~\cite{gini_variahilita_1913} or Nakamoto~\cite{srinivasan_quantifying_2017} coefficients, or  the Herfindahl--Hirschman Index (HHI)~\cite{herfindahl_concentration_1950,hirschman_national_1980}, applied directly to token distributions across addresses~\cite{fritsch_analyzing_2024}. 
However, Yaish et al.~\cite{yaish_inequality_2026} prove that no meaningful decentralization measure operating solely on token distributions can be robust to \emph{Sybil splitting}, i.e., a trivial manipulation in pseudonymous settings like DAOs where an actor distributes their tokens across multiple addresses.

\paragraph{Behavioral Clustering and Information-Theoretic Diversity.}
These negative results, however, ignore the underlying incentive structures of DAOs: because token ownership derives value from influencing outcomes, Sybil addresses belonging to a single actor must coordinate to exert influence and exhibit similar voting behavior. Following earlier work on address clustering~\cite{sun_voter_nodate}, Fábrega et al.~\cite{fabrega_voting-bloc_2025} proposed to measure decentralization  with Voting-Bloc Entropy (VBE), which clusters addresses based on historical voting patterns, aggregates the token supply at the cluster level, and evaluates the entropy of the resulting distribution. 
Crucially, this ``clustering-then-entropy'' procedure can be viewed as a specific instance of metric entropy. Rather than relying on an explicit clustering step, rate-distortion theory~\cite{shannon_coding_1993} directly quantifies the minimum information required to represent a dataset up to a specified resolution bound, establishing $\varepsilon$-entropy as a central solution concept~\cite{le_cam_epsilon_1972,smieja_entropy_2011,smieja_entropy_2015}.
To avoid the artificial discontinuities of hard resolution bounds, Leinster and Cobbold offer a smooth, axiomatically grounded alternative~\cite{leinster_maximum_2011, leinster_measuring_2012}. Building on classical diversity indices~\cite{rao_diversity_1982, vajapeyam_understanding_2014, jost_2006}, this framework measures ecosystem diversity by directly integrating the continuous similarity between populations, thereby discounting correlated entities without requiring arbitrary partitions.

\section{Voting-Bloc Entropy and its Limitations}\label{sec:VBE_lim}

The Voting-Bloc Entropy (VBE) framework~\cite{fabrega_voting-bloc_2025} proceeds in three steps: first, each address is embedded in a metric space that captures its behavioral similarity to other addresses; second, addresses are partitioned into ``voting blocs'' using a clustering algorithm; and third, a probability distribution over addresses---a priori the fraction of tokens owned---is aggregated at the bloc level, and its entropy is reported as the decentralization score. 
While this approach is conceptually appealing, we identify several theoretical and methodological shortcomings in~\cite{fabrega_voting-bloc_2025}, as well as in their  practical implementation~\cite{fabrega_voting_2025}.

\begin{figure}[htb]
    \centering
    \begin{tikzpicture}[
    scale=0.8,
    x=1.4cm, y=1.4cm,   
    point/.style={circle, fill=black, inner sep=0pt, minimum size=5pt},
    clusterA/.style={fill=plotBlue!20, draw=plotBlue!70, thick},
    clusterB/.style={fill=plotOrange!20, draw=plotOrange!70, thick},
    dist/.style={gray, thin, dashed},
    dlbl/.style={font=\scriptsize, text=gray!80!black, inner sep=1pt},
    lbl/.style={font=\small},
    wlbl/.style={font=\scriptsize, text=black!65},
    ]
    \newcommand{\centroidmark}[1]{%
        \draw[red!70!black!70, very thick] ($(#1)+(-0.1,-0.1)$) -- ($(#1)+(0.1,0.1)$);
        \draw[red!70!black!70, very thick] ($(#1)+(-0.1,0.1)$) -- ($(#1)+(0.1,-0.1)$);
    }

    \begin{scope}
        \coordinate (A) at (0,0);
        \coordinate (B) at (1,0);
        \coordinate (C) at (0.5,1);

        \draw[clusterA] ($(A)!0.5!(B)$) ellipse [x radius=0.72, y radius=0.18];
        \draw[clusterB] (C) circle (0.21);


        \node[point] at (A) {};
        \node[lbl, below=5pt] at (A) {$A$};
        \node[wlbl, left=6pt] at (A) {$\tfrac14$};
        \node[point] at (B) {};
        \node[lbl, below=5pt] at (B) {$B$};
        \node[wlbl, right=6pt] at (B) {$\tfrac14$};
        \node[point] at (C) {};
        \node[lbl, above=5pt] at (C) {$C$};
        \node[wlbl, right=7pt] at (C) {$\tfrac12$};

        \coordinate (mAB) at ($(A)!0.5!(B)$);
        \centroidmark{mAB}
        \centroidmark{C}

        \node[lbl, align=center] at (0.5,-0.95)
            {$\textcolor{plotBlue}{\{A,B\}}\mid\textcolor{plotOrange}{\{C\}}$, cost $0.5$\\ VBE $=1$ bit};
    \end{scope}

    \begin{scope}[shift={(3.5,0)}]
        \coordinate (A) at (0,0);
        \coordinate (B) at (1,0);
        \coordinate (C) at (0.5,1);

        \draw[clusterA] (A) circle (0.21);
        \draw[clusterB, rotate around={116.565:($(B)!0.5!(C)$)}]
            ($(B)!0.5!(C)$) ellipse [x radius=0.78, y radius=0.18];

        \node[point] at (A) {};
        \node[lbl, below=5pt] at (A) {$A^{(N)}$};
        \node[wlbl, left=9pt] at (A) {$\tfrac14$};
        \node[point] at (B) {};
        \node[lbl, below=5pt] at (B) {$B$};
        \node[wlbl, right=6pt] at (B) {$\tfrac14$};
        \node[point] at (C) {};
        \node[lbl, above=5pt] at (C) {$C$};
        \node[wlbl, left=7pt] at (C) {$\tfrac12$};

        \centroidmark{A}
        \coordinate (mBC) at ($(B)!0.5!(C)$);
        \centroidmark{mBC}

        \node[lbl, align=center] at (0.5,-0.95)
            {$\textcolor{plotBlue}{\{A^{(N)}\}}\mid\textcolor{plotOrange}{\{B,C\}}$, cost $0.625$\\ VBE $=0.811$ bits};
    \end{scope}

    \draw[-{Stealth[length=3mm]}, very thick, black] (1.7,0.45) -- (2.85,0.45)
        node[midway, above, font=\small, align=center] {Split $A$ into\\ $N\ge2$ copies};

    \end{tikzpicture}
    \caption{$k$-means (squared Euclidean cost, $k=2$) and the resulting VBE are not robust to Sybil splitting. Points sit at $A=(0,0)$, $B=(1,0)$, $C=(\tfrac12,1)$ with token shares $\tfrac14,\tfrac14,\tfrac12$; crosses mark centroids. Left: the optimal partition is $\{A,B\}\mid\{C\}$. Right: splitting $A$ into $N$ perfect copies pulls the centroid of $\{A^{(N)},B\}$ to $(\tfrac{1}{N+1},0)$, raising its cost to $N/(N+1)$, above the $0.625$ of $\{B,C\}$ for $N\ge 2$. The partition flips and the token-weighted entropy drops from $1$ to $0.811$ bits.}
    \Description{Two side-by-side panels with three points, A at bottom left, B at bottom right and C on top, forming an isosceles triangle. Small fractions next to the points give token shares of one quarter for A and B and one half for C. In the left panel, A and B are enclosed in one blue cluster and C alone in an orange cluster, with red crosses marking cluster centroids; the label reads cost 0.5 and VBE 1 bit. An arrow labelled ``Split A into N at least 2 copies'' leads to the right panel, where the copies of A form their own blue cluster and B and C are enclosed together in an orange cluster; the label reads cost 0.625 and VBE 0.811 bits.}
    \label{fig:k-means_not_robust}
\end{figure}
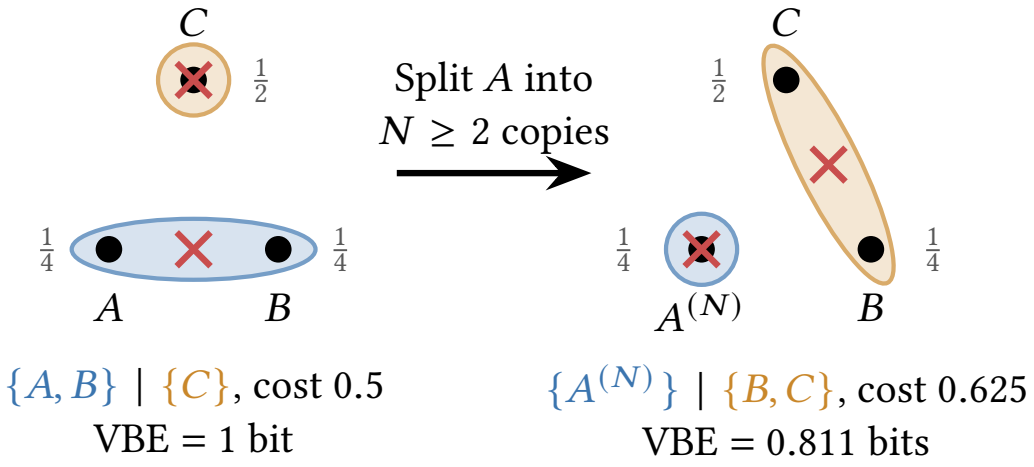

On the theoretical side first, F\'abrega et al. argue that VBE is exactly invariant to Sybil splitting (Theorem 4.2 in~\cite{fabrega_voting-bloc_2025}).\footnote{F\'abrega et al.'s original theorem is formulated over abstract \emph{players}---economic actors with a utility function, who may control several addresses---rather than addresses directly. For simplicity of exposition, we conflate the two throughout the rest of this paper, and similarly conflate VBE with its observable variant oVBE.} 
Their proof relies on two assumptions on admissible clustering algorithms: $(1)$ any two $\varepsilon$-apathetic players are clustered together, and $(2)$ any two players whose utilities agree in sign on every election are clustered together.
We argue that these conditions are very restrictive: a clustering function $C$ verifying hypotheses $(1)$ and $(2)$ must cluster all players together upon addition of apathetic players. Indeed, for each original player, we can introduce an apathetic player with the exact same sign on every election: then hypothesis $(2)$ ensures that the initial player is clustered with the new apathetic player. Since all apathetic players are clustered together by hypothesis $(1)$ and $C$ is an equivalence relation, all players end up in the same cluster.
More fundamentally, however, what Theorem 4.2's proof actually requires is not simply that Sybil addresses end up in the same bloc as their original, but that the \emph{entire rest of the partition remains unchanged} once the clones are added. Yet $k$-means---one of the clustering algorithms F\'abrega et al. recommend~\cite{fabrega_voting-bloc_2025} and the one used in their released implementation~\cite{fabrega_voting_2025}---does not satisfy this property: as Figure~\ref{fig:k-means_not_robust} illustrates, adding clones of a single point may change the optimal partition, and with it the reported VBE.

Independent of the theoretical issue above, the current implementation of VBE~\cite{fabrega_voting_2025} presents several worrying issues.
First, the notion of distance used between categorical voting choices does not respect negation symmetry: each option is mapped to a different integer depending on their arrival order in the voting log, and distance is measured between these ranks, such that ``Abstain'' may be treated as closer to ``Yes'' than to ``No'', or the reverse.
Second, the probability distribution over addresses only accounts for voters that are active within a given window, structurally excluding the ``inactivity whale''---the bloc of non-participating token holders that F\'abrega et al. themselves identify as a major centralizing force (Result~\#2 in~\cite{fabrega_voting-bloc_2025}).
Third and most importantly: while VBE is defined, per Definition~1 in~\cite{fabrega_voting-bloc_2025}, as the entropy of the token distribution $p^{\mathrm{tok}}_\ell$ across blocs, the released implementation instead computes entropy over the address distribution $p^{\mathrm{add}}_\ell$, i.e., the fraction of addresses (rather than tokens) belonging to cluster $\ell$. 
This substitution is deleterious: as a normalized address count, $p^{\mathrm{add}}$ is not robust to Sybil splitting even if the underlying clustering were, undermining the very property Theorem~4.2 is meant to guarantee.

\begin{table}[thbp]
    \centering
    \caption{Average oVBE values over windows, both on- and off-chain. The highest values, corresponding to lower centralization, are underlined.}
        \begin{tabular}{lcrrrr}
        \toprule
        \textbf{Platform} & \textbf{Windows} & $\mathbf{H_\mathrm{min}^\mathrm{tok}}$ & $\mathbf{H_\mathrm{Sha}^\mathrm{tok}}$ & $\mathbf{H_\mathrm{min}^\mathrm{add}}$ & $\mathbf{H_\mathrm{Sha}^\mathrm{add}}$ \\
        \midrule
        Snapshot & 120 & 0.256 & 0.641 & \underline{0.782} & \underline{1.305} \\
        Tally    &  60 & \underline{0.571} & \underline{1.144} & 0.665 & 1.139 \\
        \bottomrule
        \end{tabular}
    
    \label{tab:two_round_vbe_results}
\end{table}

These methodological errors are especially impactful since they underpin the validation of the entire pipeline. Indeed, F\'abrega et al. validate VBE via a two-round strategy, comparing an off-chain ``temperature check'' (typically on Snapshot) against the final on-chain vote, arguing the first round facilitates consensus, so the second should show greater alignment and thus lower measured decentralization.
First, it is unclear this hypothesis should hold at all: the two rounds face distinct institutional constraints---Snapshot voting is off-chain and costless, while on-chain voting requires transaction fees~\cite{uniswap_docs_beginners_nodate}---which alone shifts participation incentives, and the elapsed time allows token ownership, address behavior, and the broader political context to change.
More importantly, though, we reproduced this procedure using the original codebase~\cite{fabrega_voting_2025} and recovered the results reported in~\cite{fabrega_voting-bloc_2025}: as suspected, these correspond to the address-weighted measures $H_{\mathrm{min}}^{\mathrm{add}}$ and $H_{\mathrm{Sha}}^{\mathrm{add}}$---i.e., the min- and Shannon entropy of $p^{\mathrm{add}}$ rather than $p^{\mathrm{tok}}$---and support the hypothesis that centralization is higher on-chain (Tally) than off-chain (Snapshot).
However, substituting back $p^{\mathrm{tok}}$---via the token-weighted counterparts $H_{\mathrm{min}}^{\mathrm{tok}}$ and $H_{\mathrm{Sha}}^{\mathrm{tok}}$, absent from the original repository---shows the exact opposite trend (Table~\ref{tab:two_round_vbe_results}).

\section{Setting \& Methodology}\label{sec:methodology}

This section introduces the tools required to formalize the alternative measure of decentralization we propose. For $k\in \mathbb{N}$, we define $[k]:=\{1,\dots,k\}$ as well as $[0,k]:=\{0,\dots,k\}$, and use the convention $x \log x = 0$ for $x=0.$

\paragraph{DAO Model.}

We model a DAO using a tuple $\left(R, N, \bm{\pi}, \bm{h}, \bm{s}\right)$, where $R,N \in \mathbb{N}$ denote the total numbers of voting rounds (proposals) and unique addresses, respectively. 
The sequence $\bm{\pi} = (\pi_r)_{r=1}^R$ describes the $R$ proposals ordered chronologically. Each proposal $\pi_r = (t_r, o_r)$ is characterized by its initiation time $t_r \in \mathbb{R}$ and set of admissible voting options $[o_r] \subseteq \mathbb{N}$. 
The history matrix $\bm{h} \in \mathbb{N}^{N \times R}$ records voting behavior across all proposals. For each address $i \in [N]$, it defines a voting history $h_i = (h_{i,r})_{r=1}^R$. The entry $h_{i,r} \in [0, o_r]$ indicates the option chosen by address $i$ at round $r$, with $h_{i,r} = 0$ denoting non-participation. When available, the \emph{Abstain} option is treated as an active choice ($h_{i,r} > 0$) distinct from non-participation, as it counts toward quorum requirements in some DAOs~\cite{openzeppelin_how_nodate}.
Finally, the supply matrix $\bm{s} \in \mathbb{R}_{\geq 0}^{N \times R}$ tracks voting power, where $s_{i,r}$ represents the tokens delegated to address $i \in [N]$ at the snapshot of round $r\in[R]$ (undelegated tokens being attributed to their holder).
We assume the $N$ addresses collectively account for the total eligible token supply across all $R$ rounds, letting $S_r = \sum_{i=1}^N s_{i,r}$ denote the total eligible supply for round $r$. 
Address churn (arrival or departure) is naturally handled by setting the token supply $s_{i,r}$ and voting action $h_{i,r}$ to zero for any rounds where the address is absent.

\paragraph{Address Embeddings, Distance Measures and Voting Weights.}

To measure centralization at time $t_r$ and bypass negative results on Sybil-proof measures~\cite{yaish_inequality_2026}, we embed each address $i\in[N]$ with its most recent history if it votes on the current proposal, i.e., $x_{i,r} := (h_{i,r-w+1}, \dots, h_{i,r})$ if $h_{i,r}>0$, and treat it as dormant otherwise, setting $x_{i,r} := (0,\dots,0)$.
Note that the choice of window size $w$ reflects a trade-off: for small values, many addresses will appear similar despite being owned by independent agents, leading to an overestimation of centralization. For larger values, the representation becomes less responsive to new addresses---requiring more observations before reliably capturing behavioral similarity---while also increasing the computational memory footprint.

We next equip the space of address embeddings with a notion of distance. Since the entries of $x_{i,r}$ are categorical, we treat each mismatch symmetrically: writing $x_{i,r}^{(k)}$ for the $k$-th entry of $x_{i,r}$, we define the discrete disagreement between addresses $i,j\in[N]$ as $\delta^{(k)}_r(i,j) = 1$ if $x^{(k)}_{i,r} \neq x^{(k)}_{j,r}$, and zero otherwise.
We thus define the Euclidean (pseudo-)distance between addresses $i,j \in [N]$ at round $r\in[R]$ as $ d_2^{r}(i,j) = \big(\sum_{k=1}^{w} \delta^{(k)}_r(i,j) \big)^{1/2}$, which takes a maximal possible value of $\sqrt{w}$ when addresses $i$ and $j$ disagree on all proposals in the window. 
This choice matches the Euclidean geometry used in~\cite{fabrega_voting_2025}, applied to one-hot encodings.

We finally associate with each address embedding $x_{i,r}$ its normalized voting-weight $p_{i,r} = s_{i,r}/S_r.$ 
Importantly, weights are normalized relative to the total eligible supply $S_r$ rather than active participants alone. This prevents the temporary inactivity of a few ``whales'' from artificially inflating decentralization scores. Furthermore, the probability distribution $p_r = (p_{i,r})_{i=1}^N$ reflects instantaneous token shares at time $t_r$ rather than a window-averaged value. 
Window-wide averaging can obscure acute concentrations of power: for example, if a single address holds the entire supply at round $1$ and then transfers $100\%$ of it to a different address at each subsequent round, an average-based metric would deceptively signal a uniform wealth distribution, even though every proposal was a total dictatorship.

The zero embedding of inactive addresses is a deliberate simplification. Keeping the history of an address inactive on $\pi_r$ is easy; assigning it a weight is not, since on-chain votes only record the voting power of current voters. Recovering it exactly requires tracking all balance transfers and delegation events, while reusing the weight of its last participation risks double counting tokens transferred or re-delegated since. Setting the history to zero instead lets clone invariance (Definition~\ref{def:invariance_to_perfect_clones}) merge all inactive addresses into a single latent point of mass $\sum_{j:\,h_{j,r}=0} p_{j,r}$, computed from $S_r$ and current voters' power alone. Discarding the earlier votes of addresses active elsewhere in the window yields a conservative measure, as moving active voters onto the dormant point is exactly our apathy perturbation, which consistently lowers measured decentralization (Section~\ref{sec:controlled_perturbation_evaluation}). Similarly, modeling delegates or token holders yields the same measure up to delegation changes within the window, as holders delegating to the same address share its history.

\paragraph{Clone-Robust Metric Entropy.}

The clustering-then-entropy pipeline underlying VBE can be seen as one specific instantiation of a more general problem: quantifying the information, or diversity, of a probability distribution over a metric space. As such, neither the clustering step nor the resulting partition are a priori necessary, and may even introduce noise into the decentralization score. We instead propose measuring decentralization using metric entropy functionals that operate directly on the underlying probabilistic (pseudo-)metric space.

Let $(E,d)$ be a pseudo-metric space, i.e., $d$ satisfies all the properties of a standard metric---such as symmetry and triangle inequality---except that distinct elements may lie at distance zero ($d(x,y)=0$ does not imply $x=y$), capturing Sybil addresses that exhibit perfectly identical voting behavior.
Let $X \subseteq E$ be a finite subset of address embeddings, and let $p$ be a discrete probability distribution over $X$ assigning each address its voting weight. We define a \emph{metric entropy} as an operator $H$ mapping the triplet $(d,X,p)$ to a non-negative real value, i.e., $H(d,X,p) \geq 0$.
Crucially, we restrict our attention to metric entropy functionals invariant to Sybil splitting: replacing an address by several exact copies of itself and redistributing its weight within copies should leave the reported decentralization unchanged.

\begin{definition}[Invariance to Perfect Clones]
\label{def:invariance_to_perfect_clones}
 A split of $x_0\in X$ replaces $(d,X,p)$ with $(d,\tilde{X},\tilde{p})$, where $\tilde{X} = X \cup \{x_1,\dots,x_m\}$ for clones $x_1,\dots,x_m \in E$ satisfying $d(x_i,x_0)=0$, and $\tilde p$ agrees with $p$ on $X \setminus \{x_0\}$ with $\sum_{i=0}^m \tilde p_{x_i} = p_{x_0}$. 
A metric entropy $H$ is invariant to perfect clones if $H(d,X,p) = H(d,\tilde X,\tilde p)$ for every such split.
\end{definition}

A natural way to quantify information in a metric space is the $\varepsilon$-entropy, introduced in~\cite{le_cam_epsilon_1972} as the minimum number of bits required to describe a random outcome up to  a fixed resolution $\varepsilon.$ Importantly, we use the following definition and result.

\begin{lemma}[$\varepsilon$-Radius Entropy]\label{lem:epsilon-invariant-to-perfect-clones}
Let $\varepsilon \geq 0$, and let $B_\varepsilon(x) = \{y \in X : d(x,y) \leq \varepsilon\}$ denote the closed $\varepsilon$-ball centered at $x \in X$, and let $p(C) = \sum_{x \in C} p_x$ for $C \subseteq X$. A partition $\mathcal{P}$ of $X$ is \emph{$\varepsilon$-acceptable} if every block $C \in \mathcal{P}$ is contained in $B_\varepsilon(x)$ for some $x \in X$; we denote by $\Pi_\varepsilon(X)$ the set of such partitions.
Then the $\varepsilon$-radius entropy defined by $H_\varepsilon(d,X,p) := \inf_{\mathcal{P} \in \Pi_\varepsilon(X)} - \sum_{C \in \mathcal{P}} p(C)\log_2 p(C)$
is invariant to perfect clones.
\end{lemma}

Each clone lies in exactly the same $\varepsilon$-balls as $x_0$, so $\Pi_\varepsilon(\tilde X)$ only differs from $\Pi_\varepsilon(X)$ in how $x_0$'s bloc may be split among clones; by concavity of Shannon entropy, such splits cannot lower the infimum, leaving $H_\varepsilon$ unchanged. 
The detailed proof is deferred to Appendix~\ref{app:proof}.
Though $H_\varepsilon$ can still be cast within the VBE framework~\cite{fabrega_voting-bloc_2025}, it replaces an arbitrary, gameable choice of clustering algorithms with the most conservative, worst-case decentralization score consistent with a given similarity threshold $\varepsilon$.
Since this infimum is computationally intractable, however, we instead use the greedy approximation $\widehat{H}_\varepsilon(d_2, x_r, p_r)$ of~\cite{smieja_entropy_2015} in our experiments, which is guaranteed to lie within an additive constant of the exact value, i.e., $H_\varepsilon(d_2, x_r, p_r) \leq \widehat{H}_\varepsilon(d_2, x_r, p_r) \le H_\varepsilon(d_2, x_r, p_r) + \log_2(\mathrm{e})$.

The key observation that allows Sybil-proof decentralization measures to bypass the impossibility result in~\cite{yaish_inequality_2026} is that, when a proposal's stakes are high enough, Sybil addresses are incentivized to coordinate. In practice, however, participation rates are typically quite low, cf.\ Table~\ref{tab:evaluation-summary}, suggesting this \emph{positive-utility hypothesis} often fails to hold.
This opens the door to an \emph{indifference diversification attack}: an attacker can freely vary Sybil votes across proposals they do not care about, thereby artificially inflating measured decentralization.
Since the underlying impossibility result rules out any defense against full apathy, we instead require that such an attack's effect be proportional to the attacker's opportunity. This can be formalized as follows.

\begin{definition}[Lipschitz Continuity]
\label{def:lipschitz_continuity}
A metric entropy functional $H$ is $K$-Lipschitz continuous if, for any two embeddings $X=\{x_i\}_{i=1}^N$, $\tilde{X}=\{\tilde{x}_i\}_{i=1}^N \subseteq E$ sharing the same probability distribution $p$,
$$\vert H(d,X,p) - H(d,\tilde{X},p)\vert \le K\max_{i\in[N]}d(x_i,\tilde{x}_i) .$$
\end{definition}

While Definition~\ref{def:invariance_to_perfect_clones} holds the geometry fixed and only redistributes probability mass locally, Lipschitz continuity instead holds $p$ fixed and perturbs the geometry itself. The two properties are logically independent: $H_\varepsilon$ is invariant to perfect clones but discontinuous (Appendix~\ref{app:proof}), while affinity entropy~\cite{liu_re-evaluating_2025} is continuous but not clone-invariant (Appendix~\ref{app:affinity_entropy}). More generally, on a connected embedding space, a hard clustering can only be continuous if it ignores the embeddings altogether, so no meaningful measure built on VBE's partition-based paradigm can be Lipschitz continuous.

We thus turn to entropy functionals that dispense with discrete partitions altogether, and adopt the similarity-sensitive entropy framework introduced in~\cite{leinster_measuring_2012}.

\begin{lemma}[Leinster Entropy]\label{lem:leinster_entropy}
For a finite set of embeddings $x_r$ and a kernel scale $\alpha > 0$, let $Z^\alpha_{ij} = \max\{0,\; 1 - d_2^r(i, j)/\sqrt{\alpha w}\}$ be a pairwise similarity matrix, and let $(Z^\alpha p_r)_i = \sum_{j=1}^N Z^\alpha_{ij} p_{j,r}$ denote the effective probability mass of addresses similar to $x_{i,r}$.
Then the Leinster entropy of order $q=1$ defined by $L_\alpha(d_2, x_r, p_r) := - \sum_{i=1}^N p_{i,r} \log_2 \big( (Z^\alpha p_r)_i \big)$
is invariant to perfect clones and $\tfrac{2N}{\ln2\sqrt{\alpha w}}$-Lipschitz continuous.
\end{lemma}

The detailed proof of Lemma~\ref{lem:leinster_entropy} is provided in Appendix~\ref{app:proof}, where we also show that the factor $N$ in the Lipschitz constant, which an attacker could inflate with Sybils, can be replaced by the number of addresses distinguishable at a given scale.
Altogether, by dispensing with the intermediate clustering step entirely, a metric entropy framework strictly generalizes VBE, and, as shown for Leinster entropy, allows for the structural guarantees needed to resolve both aforementioned failure modes: Sybil splitting and indifference diversification.

\paragraph{Validation Strategy.}

Given the negative results on the two-round validation strategy of~\cite{fabrega_voting-bloc_2025} reported in Section~\ref{sec:VBE_lim}, we instead seek to validate our decentralization metrics through \emph{controlled perturbations}, isolating changes in address structure, participation, and voting behavior while keeping other parameters fixed. Specifically, we define three targeted perturbations parametrized by their intensity $f\in[0,1]$:

\begin{itemize}
    \item \emph{Sybil Split:} The voting weight $p_{i,r}$ of the active address with the largest voting power  is split uniformly between $\max\{1, \lfloor 100 f\rfloor\}$ Sybil addresses with identical embeddings. This dilutes the token distribution without altering the behavioral diversity, and a Sybil-proof decentralization measure should remain unchanged.

    \item \emph{Apathy Injection:} A random fraction $f$ of currently active addresses is rendered inactive across all proposals in the window. Because this effectively shifts voting power toward the already substantial, non-participating latent mass (cf. Table~\ref{tab:evaluation-summary}), the measured decentralization should decrease.

    \item \emph{Herding Injection:} A random fraction $f$ of currently active addresses mimics the voting behavior of the active address with the largest voting power. By artificially inflating behavioral alignment, the decentralization measure should decrease.

\end{itemize}
Note that apathy is a special case of herding, with the dormant latent point as leader.

Finally, we consider a fourth perturbation that simulates an \emph{indifference diversification attack}. 
For each window, we select the address with the largest voting power among those that did not participate in at least half of the proposals, and split its voting weight equally among $100$ Sybils that initially share its exact voting history. 
To obtain fine-grained attack intensities, we replicate each proposal of the window $20$ times, dividing distances by $\sqrt{20}$ to keep them normalized. 
We then select five of its non-participations, i.e., half the window, and diversify a random fraction $f\in[0,1]$ of their $100$ replicas, evenly spreading the Sybils across the observed options, including non-participation.
We expect measured decentralization to increase under this attack; what matters, however, is not this increase itself, but whether it grows continuously and proportionally with the attack strength $f$, rather than  uncontrolled discrete jumps.

\paragraph{Baselines.} 

We evaluate our approach against two baselines instantiating the VBE framework: the address-weighted Shannon entropy $H_\mathrm{Sha}^\mathrm{add}$, deployed by F\'abrega et al. in their two-round validation and codebase~\cite{fabrega_voting_2025}, and its token-weighted counterpart $H_\mathrm{Sha}^\mathrm{tok}$, implicit in their theoretical definition~\cite{fabrega_voting-bloc_2025}. Both retain the original $k$-means clustering ($k=3$), but use our own embeddings $x_r$, distance $d_2$, and token weights $p_{i,r}$ in place of the flaws identified in Section~\ref{sec:VBE_lim}, isolating the effect of the clustering step itself.
Letting $C_{1,r}, C_{2,r}, C_{3,r}$ denote the resulting clusters, we define the aggregated token distribution $p_{\ell,r}^{\mathrm{tok}} = \sum_{i \in C_{\ell,r}} p_{i,r}$ and address distribution $p_{\ell,r}^{\mathrm{add}} = |C_{\ell,r}| / \sum_{m \in [3]} |C_{m,r}|$, $\ell \in [3]$, giving $ H_\mathrm{Sha}^\mathrm{tok}(x_r, s_r) := -\sum_{\ell\in[3]} p_{\ell,r}^{\mathrm{tok}} \log_2(p_{\ell,r}^{\mathrm{tok}})$ and $H_\mathrm{Sha}^\mathrm{add}(x_r, s_r) 
:= -\sum_{\ell\in[3]} p_{\ell,r}^{\mathrm{add}} \log_2(p_{\ell,r}^{\mathrm{add}}).$

We adopt Shannon entropy here rather than the min-entropy functional used in~\cite{fabrega_voting-bloc_2025,fabrega_voting_2025} to ensure a fair comparison with our own Shannon-based $L_\alpha$ and $H_\varepsilon$; substituting min-entropy back yields highly similar results, cf. Section~\ref{sec:VBE_lim}.

\section{Data Collection and Preprocessing}\label{sec:dataset}

\subsection{Proposal and Vote Extraction}

To conduct our comparative analysis, we collected governance proposals and voting records from six DAOs---Uniswap, Aave, Compound, ENS, Nouns, and Arbitrum---spanning the genesis of each DAO's on-chain governance up to April 2026, except for Aave, where data cover December 2020 to December 2023. Proposal and voting data were extracted via the blockchain indexing platform Dune Analytics~\cite{dune_make_nodate}; the SQL queries used are publicly available in our \href{https://anonymous.4open.science/r/Measuring-Decentralization-in-DAOs-6846/README.md}{replication repository} for full reproducibility.
In particular, we extracted for each cast vote  the fields required to instantiate our model $(\bm{\pi}, \bm{h}, \bm{s})$: the voter address, the proposal ID, the chosen option, and the associated voting power. For each proposal, we further extracted its initiation time $t_r$ and the eligible voting supply $S_r$ at that time.
Prior to any filtering, this raw dataset comprised a total of 2,143 proposals, yielding 1,057,054 total cast votes by 185,486 distinct voter addresses across the six DAOs. Table~\ref{tab:data_summary} summarizes the total number of proposals, voting events, and distinct voters captured in this initial raw collection per DAO.
The preprocessing step then simply filters out proposals that received zero total votes, as they provide no behavioral data for distance calculations.

\begin{table}[htbp]
    \centering
    \caption{Raw dataset per DAO, before filtering.}
    \label{tab:data_summary}
    \begin{tabular}{c c c c}
        \hline
        \textbf{DAO} & \textbf{Proposals} & \textbf{Voting Events} & \textbf{Nb. Addresses} \\
        \hline
        Aave & 417 & 27,498 & 9,642 \\
        Arbitrum & 84 & 904,145 & 160,312 \\
        Compound & 525 & 23,426 & 4,596 \\
        ENS & 68 & 10,040 & 3,861 \\
        Nouns & 954 & 30,851 & 3,873 \\
        Uniswap & 95 & 61,094 & 23,226 \\
        \hline
    \end{tabular}
\end{table}

\subsection{Estimation of Eligible Voting Token Supply} \label{sec:eligible-voting-supply}

\newcommand{\pertband}[4]{%
  \addplot[name path=lo#4, draw=none, forget plot] table[col sep=comma, x=frac, y=lower70]{#3};
  \addplot[name path=hi#4, draw=none, forget plot] table[col sep=comma, x=frac, y=upper70]{#3};
  \addplot[#1, fill opacity=0.13, draw=none, forget plot] fill between[of=lo#4 and hi#4];
  \addplot[#1, solid, mark=#2, mark size=1.6pt, mark options={draw=none, fill=#1}, forget plot]
    table[col sep=comma, x=frac, y=mean]{#3};
}
\newcommand{\pertdashed}[3]{%
  \addplot[#1, dashed, mark=#2, mark size=1.3pt, mark options={draw=none, fill=#1, solid}, forget plot,
           error bars/.cd, y dir=both, y explicit,
           error bar style={line width=0.6pt, solid},
           error mark options={rotate=90, mark size=1.5pt, line width=0.6pt, solid}]
    table[col sep=comma, x=frac, y=mean,
          y error plus expr=\thisrow{upper70}-\thisrow{mean},
          y error minus expr=\thisrow{mean}-\thisrow{lower70}]{#3};
}
\def\pdir{figures/data/uniswap/fc_submission}

\begin{figure*}[t]
\centering
\begin{tikzpicture}
\begin{groupplot}[
    group style={group size=3 by 1, horizontal sep=0.5cm,
                 yticklabels at=edge left, ylabels at=edge left},
    width=0.37\textwidth, height=0.30\textwidth,
    xmin=0, xmax=1, ymin=-1.05, ymax=1.0,
    xtick={0,0.2,0.4,0.6,0.8,1},
    ytick={-1,-0.75,-0.5,-0.25,0,0.25,0.5,0.75,1},
    yticklabel={\pgfmathparse{100*\tick}\pgfmathprintnumber[fixed,precision=0]{\pgfmathresult}\%},
    xlabel={Perturbation intensity $f$},
    ylabel={Relative change},
    grid=major, major grid style={draw=gray!25},
    tick align=inside,
    tick label style={font=\scriptsize},
    label style={font=\footnotesize},
    every axis plot/.append style={line width=1pt},
]
\nextgroupplot[
    legend to name=pertlegend,
    legend columns=3,
    legend style={draw=none, font=\footnotesize, /tikz/every even column/.append style={column sep=1em}},
    legend image post style={line width=1pt},
]
\pertband{plotBlue}{*}{\pdir/uni_leinster_normalized_sybil.csv}{LS}
\pertband{plotOrange}{square*}{\pdir/uni_leinster_normalized_apathy.csv}{LA}
\pertband{plotGreen}{triangle*}{\pdir/uni_leinster_normalized_herding.csv}{LH}
\pertdashed{plotBlue}{*}{\pdir/uni_epsilon_normalized_sybil.csv}
\pertdashed{plotOrange}{square*}{\pdir/uni_epsilon_normalized_apathy.csv}
\pertdashed{plotGreen}{triangle*}{\pdir/uni_epsilon_normalized_herding.csv}
\addlegendimage{plotBlue, mark=*, mark size=1.6pt, mark options={draw=none, fill=plotBlue}}
\addlegendentry{Sybil splitting}
\addlegendimage{plotOrange, mark=square*, mark size=1.6pt, mark options={draw=none, fill=plotOrange}}
\addlegendentry{Apathy}
\addlegendimage{plotGreen, mark=triangle*, mark size=1.6pt, mark options={draw=none, fill=plotGreen}}
\addlegendentry{Herding}

\nextgroupplot[xmax=0.8, xtick={0,0.2,0.4,0.6,0.8}]
\pertband{plotBlue}{*}{\pdir/uni_vbe_vbe-shannon_normalized_sybil.csv}{TS}
\pertband{plotOrange}{square*}{\pdir/uni_vbe_vbe-shannon_normalized_apathy.csv}{TA}
\pertband{plotGreen}{triangle*}{\pdir/uni_vbe_vbe-shannon_normalized_herding.csv}{TH}

\nextgroupplot[xmax=0.8, xtick={0,0.2,0.4,0.6,0.8}]
\pertband{plotBlue}{*}{\pdir/uni_vbe_vbe-shannon-unweighted_normalized_sybil.csv}{AS}
\pertband{plotOrange}{square*}{\pdir/uni_vbe_vbe-shannon-unweighted_normalized_apathy.csv}{AA}
\pertband{plotGreen}{triangle*}{\pdir/uni_vbe_vbe-shannon-unweighted_normalized_herding.csv}{AH}
\end{groupplot}
\node[anchor=south] at ($(group c2r1.north)+(0,0.15cm)$) {\pgfplotslegendfromname{pertlegend}};
\foreach \c/\txt/\lab in {
    1/{$L_\alpha$ (full line) and $\widehat H_\varepsilon$ (dashed line).}/fig:pert_ours,
    2/{$H^{\mathrm{tok}}_{\mathrm{Sha}}$.}/fig:pert_vbe_tok,
    3/{$H^{\mathrm{add}}_{\mathrm{Sha}}$.}/fig:pert_vbe_add}{
  \node[anchor=north, text width=0.33\textwidth, align=center, inner sep=0pt]
    at ($(group c\c r1.outer south)+(0,-0.05cm)$) {\subcaption{\txt}\label{\lab}};
}
\end{tikzpicture}
\caption{Average relative change in decentralization $(H_{\mathrm{pert}}-H_{\mathrm{base}})/H_{\mathrm{base}}$ under Sybil splitting, apathy, and herding of increasing intensity $f$ on Uniswap. 70\% ranges are reported.}
\Description{Three side-by-side line plots sharing a vertical axis of relative change from -100\% to +100\% against perturbation intensity, from 0 to 1 for the Leinster and epsilon-radius entropies and from 0 to 0.8 for the two VBE variants. For the Leinster and epsilon-radius entropies, Sybil splitting stays at zero, apathy decreases steadily to -100\%, and herding decreases to about -35\%. For both VBE variants, Sybil splitting and herding fluctuate around zero with wide ranges, and only apathy decreases consistently.}
\label{fig:perturbations}
\end{figure*}

Determining the exact historical ground truth for eligible governance supply is challenging, as on-chain data rarely clarify whether specific balances are functionally locked, strategically inactive, or mobilizable. We therefore construct a conservative estimate of eligible supply from observable token balances and a limited set of exclusion rules based on identifiable contracts or addresses.

Our methodology follows three steps: (1) we leverage project documentation and CoinMarketCap~\cite{coinmarketcap_cryptocurrency_nodate} to identify an initial list of non-circulating addresses; (2) we verify these addresses on-chain to separate smart contracts from externally owned accounts (EOAs); and (3) we analyze smart contract logic to exclude balances that are programmatically restricted from voting, such as tokens locked in vesting contracts, timelocks, or protocol treasuries.

Crucially, EOAs---including those of founders or early contributors---are retained within the eligible supply. Because these balances remain technically liquid and mobilizable at the blockchain level, omitting them would require unverifiable behavioral assumptions and risk understating the total voting power that could, in principle, be mobilized. Additional details 
are provided in Appendix~\ref{sec:per_dao_eligible_voting_supply}.

\section{Experimental Results}\label{sec:experiments}

We evaluate the proposed decentralization measures on the six DAO governance datasets. Unless stated otherwise, all results use window size $w=10$, threshold radius $\varepsilon=1$ (at most one disagreement with the ball's center), and the matching kernel scale $\alpha=0.2$ (zero similarity from two disagreements on). 
Experiments ran on a desktop (AMD Ryzen 5 5600X, 32 GB RAM), typically within minutes, except for Arbitrum, whose windows reach about 40,000 voters and required an 80 GB RAM node, with about three hours per full perturbation experiment.

\subsection{Controlled Perturbations}
\label{sec:controlled_perturbation_evaluation}

We apply the controlled perturbation strategy detailed in Section~\ref{sec:methodology} to evaluate \emph{directionality} (whether scores move in the expected direction, or appropriately remain static) and \emph{sensitivity} (whether stronger perturbations yield larger, proportional changes). Figure~\ref{fig:perturbations} presents the results of the Sybil split, apathy, and herding perturbations on the Uniswap DAO across all four decentralization measures. For the VBE baselines $H_{\mathrm{Sha}}^{\mathrm{tok}}$ and $H_{\mathrm{Sha}}^{\mathrm{add}}$, perturbation intensity is capped at $f=0.8$: at $f=1$, the perturbed data for apathy and herding lacks sufficient distinct behavioral profiles to support the required $k$-means clustering ($k=3$).

Consistent with their theoretical properties in Lemmas~\ref{lem:epsilon-invariant-to-perfect-clones} and~\ref{lem:leinster_entropy}, both $\widehat{H}_\varepsilon$ and $L_\alpha$ remain entirely insensitive to Sybil splitting. 
In contrast, Sybil splitting artificially inflates decentralization for both VBE baselines $H_{\mathrm{Sha}}^{\mathrm{tok}}$ and $H_{\mathrm{Sha}}^{\mathrm{add}}$, with relative increases in entropy reaching 4.7\% and 18.4\%, respectively.
Regarding apathy, we observe that $L_\alpha$, $\widehat{H}_\varepsilon$, and $H_{\mathrm{Sha}}^{\mathrm{tok}}$ all exhibit a clear, monotonic decay in measured decentralization, correctly converging toward zero at maximum intensity ($f=1$) where all voters cease participating altogether.
For herding, both $L_\alpha$ and $\widehat{H}_\varepsilon$  decrease monotonically with comparable magnitudes, whereas both VBE baselines  $H_{\mathrm{Sha}}^{\mathrm{tok}}$ and $H_{\mathrm{Sha}}^{\mathrm{add}}$ behave non-monotonically and only reflect increased centralization at the most extreme perturbation intensities.
Overall, both $L_\alpha$ and $\widehat{H}_\varepsilon$ pass all three tests with consistent, well-behaved responses, while the VBE baselines show inconsistent directionality and sensitivity across perturbations. Moreover, $L_\alpha$ is consistently less noisy across windows than all other measures, including $\widehat{H}_\varepsilon$.

\begin{figure*}[htb]
    \centering
    \begin{minipage}[t]{0.49\textwidth}
        \centering
        \begin{tikzpicture}
\begin{axis}[
    width=0.97\linewidth,
    height=0.7\linewidth,
    xlabel={Perturbation intensity $f$},
    ylabel={Relative change},
    xmin=0, xmax=1,
    ymin=0,
    grid=major,
    major grid style={draw=gray!25},
    tick align=inside,
    legend pos=north west,
    legend cell align={left},
    legend style={draw=none, fill=none, font=\small},
    legend columns=2,
    yticklabel={
        \pgfmathparse{100*\tick}
        \pgfmathprintnumber[fixed,precision=0]{\pgfmathresult}\%
    },
    every axis plot/.append style={line width=1pt},
]

\addplot[black, dashed, forget plot] coordinates {(0,0) (1,0)};


\addplot[
    name path=vbeshannonlow,
    plotGreen,
    dashed,
    line width=0.45pt,
    opacity=0.65,
    forget plot
]
table[col sep=comma, x=frac, y=lower70]
{figures/data/uniswap/uni_vbe_continuity_vbe-shannon_normalized.csv};

\addplot[
    name path=vbeshannonhigh,
    plotGreen,
    dashed,
    line width=0.45pt,
    opacity=0.65,
    forget plot
]
table[col sep=comma, x=frac, y=upper70]
{figures/data/uniswap/uni_vbe_continuity_vbe-shannon_normalized.csv};

\addplot[
    plotGreen,
    fill opacity=0.06,
    draw=none,
    forget plot
]
fill between[of=vbeshannonlow and vbeshannonhigh];

\addplot[
    name path=sybillow,
    plotBlue,
    dashed,
    line width=0.45pt,
    opacity=0.65,
    forget plot
]
table[col sep=comma, x=frac, y=lower70]
{figures/data/uniswap/uni_continuity_epsilon_normalized.csv};

\addplot[
    name path=sybilhigh,
    plotBlue,
    dashed,
    line width=0.45pt,
    opacity=0.65,
    forget plot
]
table[col sep=comma, x=frac, y=upper70]
{figures/data/uniswap/uni_continuity_epsilon_normalized.csv};

\addplot[
    plotBlue,
    fill opacity=0.12,
    draw=none,
    forget plot
]
fill between[of=sybillow and sybilhigh];

\addplot[
    name path=apathylow,
    plotOrange,
    dashed,
    line width=0.45pt,
    opacity=0.65,
    forget plot
]
table[col sep=comma, x=frac, y=lower70]
{figures/data/uniswap/uni_continuity_leinster_normalized.csv};

\addplot[
    name path=apathyhigh,
    plotOrange,
    dashed,
    line width=0.45pt,
    opacity=0.65,
    forget plot
]
table[col sep=comma, x=frac, y=upper70]
{figures/data/uniswap/uni_continuity_leinster_normalized.csv};

\addplot[
    plotOrange,
    fill opacity=0.12,
    draw=none,
    forget plot
]
fill between[of=apathylow and apathyhigh];





\addplot[
    plotBlue,
    solid,
    mark=none,
    forget plot
]
table[col sep=comma, x=frac, y=mean]
{figures/data/uniswap/uni_continuity_epsilon_normalized.csv};

\addplot[
    plotOrange,
    solid,
    mark=none,
    forget plot
]
table[col sep=comma, x=frac, y=mean]
{figures/data/uniswap/uni_continuity_leinster_normalized.csv};

\addplot[
    plotGreen,
    solid,
    mark=none,
    forget plot
]
table[col sep=comma, x=frac, y=mean]
{figures/data/uniswap/uni_vbe_continuity_vbe-shannon_normalized.csv};

\addplot[
    plotRed,
    solid,
    mark=none,
    forget plot
]
table[col sep=comma, x=frac, y=mean]
{figures/data/uniswap/uni_vbe_continuity_vbe-shannon-unweighted_normalized.csv};

\addlegendimage{plotBlue, solid}
\addlegendentry{$\widehat H_\varepsilon$}

\addlegendimage{plotOrange, solid}
\addlegendentry{$L_\alpha$}

\addlegendimage{plotGreen, solid}
\addlegendentry{$H_{\mathrm{Sha}}^{\mathrm{tok}}$}

\addlegendimage{plotRed, solid}
\addlegendentry{$H_{\mathrm{Sha}}^{\mathrm{add}}$}

\end{axis}
\end{tikzpicture}
        \captionof{figure}{
        Average relative change in decentralization $(H_{\mathrm{pert}}-H_{\mathrm{base}})/H_{\mathrm{base}}$ under indifference diversification attacks of increasing strength on Uniswap. Shaded bands indicate the 70\% range across windows. The interval for $H_{\mathrm{Sha}}^{\mathrm{add}}$ is omitted for clarity, as its upper bound reaches 69.4\%}
        \label{fig:uni_continuity}
    \end{minipage}
    \hfill
    \begin{minipage}[t]{0.49\textwidth}
        \centering
        \begin{tikzpicture}
    \begin{axis}[
        width=0.97\linewidth,
        height=0.7\linewidth,
        xlabel={Kernel scale \(\alpha\)},
        ylabel={Mean entropy},
        xmin=0,
        ymin=0,
        xmax=1,
        grid=both,
        legend style={
            at={(0.97,0.97)},
            anchor=north east,
            draw=none,
            fill=none,
            font=\small
        },
    ]
        \addplot[
            name path=epsilonLow,
            draw=none,
            forget plot
        ]
        table[
            col sep=comma,
            x expr={(\thisrow{epsilon_value}^2+1)/10},
            y=lower70
        ]{figures/data/uniswap/fc_submission/epsilon_sensitivity_summary.csv};

        \addplot[
            name path=epsilonHigh,
            draw=none,
            forget plot
        ]
        table[
            col sep=comma,
            x expr={(\thisrow{epsilon_value}^2+1)/10},
            y=upper70
        ]{figures/data/uniswap/fc_submission/epsilon_sensitivity_summary.csv};

        \addplot[
            plotBlue,
            fill opacity=0.15,
            draw=none,
            forget plot
        ]
        fill between[of=epsilonLow and epsilonHigh];

        \addplot+[
            mark=*,
            thick,
            color=plotBlue,
            mark options={draw=plotBlue, fill=plotBlue},
        ]
        table[
            col sep=comma,
            x expr={(\thisrow{epsilon_value}^2+1)/10},
            y=mean
        ]{figures/data/uniswap/fc_submission/epsilon_sensitivity_summary.csv};
        \addlegendentry{$\widehat{H}_\varepsilon$}

        \addplot[
            name path=alphaLow,
            draw=none,
            forget plot
        ]
        table[
            col sep=comma,
            x=alpha_value,
            y=leinster_lower70
        ]{figures/data/uniswap/fc_submission/alpha_leinster_summary.csv};

        \addplot[
            name path=alphaHigh,
            draw=none,
            forget plot
        ]
        table[
            col sep=comma,
            x=alpha_value,
            y=leinster_upper70
        ]{figures/data/uniswap/fc_submission/alpha_leinster_summary.csv};

        \addplot[
            plotOrange,
            fill opacity=0.15,
            draw=none,
            forget plot
        ]
        fill between[of=alphaLow and alphaHigh];

        \addplot+[
            mark=square*,
            thick,
            color=plotOrange,
            mark options={draw=plotOrange, fill=plotOrange},
        ]
        table[
            col sep=comma,
            x=alpha_value,
            y=leinster_mean
        ]{figures/data/uniswap/fc_submission/alpha_leinster_summary.csv};
        \addlegendentry{$L_\alpha$}
    \end{axis}
\end{tikzpicture}
        \captionof{figure}{Sensitivity of $\widehat{H}_\varepsilon$ and $L_\alpha$ to their scale parameters on Uniswap, with $\varepsilon$ mapped to $\alpha = (\varepsilon^2+1)/w$; $\widehat{H}_\varepsilon$ is piecewise constant, changing only as $\varepsilon$ crosses some $\sqrt{k}$. Shaded bands show 70\% range across windows.}
        \label{fig:combined_sensitivity}
    \end{minipage}
    \Description{Two line charts side by side. Left: relative change in decentralization on Uniswap versus indifference attack strength f from 0 to 1, one line per measure with a shaded band; all measures increase with f, Leinster entropy smoothly, while epsilon-radius entropy rises in discrete jumps. Right: mean entropy versus kernel scale alpha for Leinster entropy and epsilon-radius entropy, with shaded bands; both decrease as alpha grows, Leinster entropy smoothly and epsilon-radius entropy as a staircase of flat steps.}
\end{figure*}

We now turn to the results of the indifference diversification attack. Since $H_\mathrm{Sha}^\mathrm{tok}$ and $H_\mathrm{Sha}^\mathrm{add}$ are already not robust to plain Sybil splitting, we include them for reference only---both jump as soon as $f>0$ and then fluctuate erratically---and focus the discussion on $L_\alpha$ and $\widehat{H}_\varepsilon$.
Results are reported in Figure~\ref{fig:uni_continuity}, averaged across proposal windows on Uniswap---which smooths but does not fully eliminate discontinuities occurring on individual windows. As expected, Leinster entropy increases smoothly and monotonically with attack intensity $f$. On the other hand, $\widehat{H}_\varepsilon$ exhibits two clear jumps: one near $f=0$, and another around $f=0.25$.

The jump at $f=0$ may seem surprising at first, since the perturbation remains below the $\varepsilon$ threshold. However, if the targeted address sits right at the boundary of the entropy-minimizing cluster, an arbitrarily small perturbation of one of its Sybils can push it outside that cluster's $\varepsilon$-ball, triggering a discrete jump in $\widehat{H}_\varepsilon$.
The second jump has a more direct explanation: $f=0.25$ diversifies $25$ of the $100$ replicas, as many as one original proposal. Since some Sybils keep non-participation on each diversified replica, they come to differ by about one full original disagreement, the tolerance of $\varepsilon=1$, slightly beyond $f=0.2$; past it, they fall outside the relevant $\varepsilon$-balls and can no longer be grouped together.
These results thus confirm experimentally that $L_\alpha$ is substantially more robust to indifference diversification than $\widehat{H}_\varepsilon$.

\subsection{Descriptive Results Across DAOs}\label{sec:descriptive}

We next report in Table~\ref{tab:evaluation-summary} summary statistics across decentralization measures and DAOs. Higher entropy values indicate higher decentralization---voting power is distributed across more distinct behavioral profiles---while lower entropy values stand for a higher degree of centralization, i.e., voting power is concentrated among fewer effective behavioral profiles. For reference, we also report three conventional, identity-centric baselines, computed over active addresses only on the same instantaneous voting powers $s_{i,r}$, but neither operating on the behavioral embeddings $x_{i,r}$ nor clone-invariant: the Gini coefficient~\cite{gini_variahilita_1913}, the Herfindahl--Hirschman Index (HHI)~\cite{herfindahl_concentration_1950,hirschman_national_1980}, and the Nakamoto coefficient~\cite{srinivasan_quantifying_2017}.

Measured decentralization varies substantially across DAOs (and time, see Appendix~\ref{app:temporal_evol}), though not uniformly across metrics. $L_\alpha$, $\widehat{H}_{\varepsilon}$, and $H_\mathrm{Sha}^\mathrm{tok}$ yield a highly consistent ranking of average historical decentralization---Nouns most decentralized, followed by Uniswap, Compound, ENS, Aave, and Arbitrum---which aligns with their respective average participation rates: as fewer addresses vote, distinguishing individual behavioral profiles becomes harder, and the metrics conservatively treat the quiet mass as potential Sybils. The strict ordering $L_\alpha > \widehat{H}_{\varepsilon} > H_\mathrm{Sha}^\mathrm{tok} $ holds throughout, though it depends on the selected hyperparameters $\alpha$ and $\varepsilon$, cf. Section~\ref{sec:sensitivity_analysis}. The remaining baselines, including $H_\mathrm{Sha}^\mathrm{add}$, instead induce markedly different rankings, with only HHI and Nakamoto  broadly consistent.

\begin{table*}[!hbt]
    \centering
     \caption{Summary statistics of decentralization measures across DAOs (ordered by decreasing Leinster entropy), averaged over proposal windows. Arrows indicate the direction of greater decentralization; cell colors are normalized per column (green: more decentralized, red: more centralized). Participation is the average share of eligible voting power cast.}
    \label{tab:evaluation-summary}
        \begin{tabular}{
            l
            !{\color{black!70}\vrule width 0.4pt} c
            !{\color{black!70}\vrule width 0.4pt} c
            !{\color{black!70}\vrule width 0.4pt} c
            !{\color{black!70}\vrule width 0.4pt} c
            !{\color{black!70}\vrule width 0.4pt} c
            !{\color{black!70}\vrule width 0.4pt} c
            !{\color{black!70}\vrule width 0.4pt} c
            !{\color{black!70}\vrule width 0.4pt} c
        }
            \toprule
            DAO
            & \(L_\alpha\,\uparrow\)
            & \(\widehat H_{\varepsilon}\,\uparrow\)
            & \(H_{\mathrm{Sha}}^{\mathrm{tok}}\,\uparrow\)
            & \(H_{\mathrm{Sha}}^{\mathrm{add}}\,\uparrow\)
            & Gini \(\downarrow\)
            & HHI \(\downarrow\)
            & Naka. \(\uparrow\)
            & Part. \(\uparrow\)\\
            \midrule

            Nouns
            & \heatcell{1.539}{0.254}{1.539}\(1.539\)
            & \heatcell{1.422}{0.226}{1.422}\(1.422\)
            & \heatcell{0.727}{0.164}{0.727}\(0.727\)
            & \heatcell{1.307}{1.025}{1.359}\(1.307\)
            & \revheatcell{0.620}{0.620}{0.995}\(0.620\)
            & \revheatcell{0.149}{0.077}{0.219}\(0.149\)
            & \heatcell{3.29}{2.58}{6.07}\(3.29\)
            & \heatcell{23.74}{2.60}{23.74}\(23.74\%\) \\

            Uniswap
            & \heatcell{0.634}{0.254}{1.539}\(0.634\)
            & \heatcell{0.541}{0.226}{1.422}\(0.541\)
            & \heatcell{0.382}{0.164}{0.727}\(0.382\)
            & \heatcell{1.025}{1.025}{1.359}\(1.025\)
            & \revheatcell{0.947}{0.620}{0.995}\(0.947\)
            & \revheatcell{0.092}{0.077}{0.219}\(0.092\)
            & \heatcell{5.57}{2.58}{6.07}\(5.57\)
            & \heatcell{8.46}{2.60}{23.74}\(8.46\%\) \\

            Compound
            & \heatcell{0.498}{0.254}{1.539}\(0.498\)
            & \heatcell{0.447}{0.226}{1.422}\(0.447\)
            & \heatcell{0.352}{0.164}{0.727}\(0.352\)
            & \heatcell{1.231}{1.025}{1.359}\(1.231\)
            & \revheatcell{0.705}{0.620}{0.995}\(0.705\)
            & \revheatcell{0.164}{0.077}{0.219}\(0.164\)
            & \heatcell{3.88}{2.58}{6.07}\(3.88\)
            & \heatcell{7.23}{2.60}{23.74}\(7.23\%\) \\

            ENS
            & \heatcell{0.370}{0.254}{1.539}\(0.370\)
            & \heatcell{0.329}{0.226}{1.422}\(0.329\)
            & \heatcell{0.247}{0.164}{0.727}\(0.247\)
            & \heatcell{1.204}{1.025}{1.359}\(1.204\)
            & \revheatcell{0.873}{0.620}{0.995}\(0.873\)
            & \revheatcell{0.077}{0.077}{0.219}\(0.077\)
            & \heatcell{5.70}{2.58}{6.07}\(5.70\)
            & \heatcell{4.21}{2.60}{23.74}\(4.21\%\) \\

            Aave
            & \heatcell{0.288}{0.254}{1.539}\(0.288\)
            & \heatcell{0.256}{0.226}{1.422}\(0.256\)
            & \heatcell{0.222}{0.164}{0.727}\(0.222\)
            & \heatcell{1.126}{1.025}{1.359}\(1.126\)
            & \revheatcell{0.790}{0.620}{0.995}\(0.790\)
            & \revheatcell{0.219}{0.077}{0.219}\(0.219\)
            & \heatcell{2.58}{2.58}{6.07}\(2.58\)
            & \heatcell{3.83}{2.60}{23.74}\(3.83\%\) \\

            Arbitrum
            & \heatcell{0.254}{0.254}{1.539}\(0.254\)
            & \heatcell{0.226}{0.226}{1.422}\(0.226\)
            & \heatcell{0.164}{0.164}{0.727}\(0.164\)
            & \heatcell{1.359}{1.025}{1.359}\(1.359\)
            & \revheatcell{0.995}{0.620}{0.995}\(0.995\)
            & \revheatcell{0.082}{0.077}{0.219}\(0.082\)
            & \heatcell{6.07}{2.58}{6.07}\(6.07\)
            & \heatcell{2.60}{2.60}{23.74}\(2.60\%\) \\

            \bottomrule
        \end{tabular}
   
\end{table*}

These aggregate-level observations are confirmed by a thorough correlation analysis between the main decentralization measures in Appendix~\ref{sec:measure-relationships}. 
Notably, this agreement extends even to $H_\mathrm{Sha}^\mathrm{tok}$, despite its reliance on a clustering step we showed both theoretically and empirically to be vulnerable under Sybil splitting, cf. Sections~\ref{sec:VBE_lim} and~\ref{sec:controlled_perturbation_evaluation} respectively. 
This suggests that current DAO governance has not yet been heavily exploited via Sybil splitting or indifference diversification, and that its centralization is instead driven by low participation---but the vulnerability remains latent, and patching it before that happens requires decentralization measures like $L_\alpha$ that are robust by construction.

\subsection{Hyperparameter Sensitivity}\label{sec:sensitivity_analysis}

All experiments so far used fixed hyperparameters; we now examine their influence on measured decentralization, focusing on the scale parameter each proposed measure relies on: the kernel scale $\alpha$ for $L_\alpha$, and the maximal admissible radius $\varepsilon$ for $\widehat{H}_\varepsilon$. Since the two parameters play the same structural role in different units, Figure~\ref{fig:combined_sensitivity} reports average decentralization across proposal windows on Uniswap on a shared $\alpha$-axis, converting $\varepsilon$ via $\alpha_{\text{eq}}(\varepsilon)=(\varepsilon^2+1)/w$---the value at which $L_\alpha$'s zero-similarity radius matches $\widehat H_\varepsilon$'s inclusion radius.

As illustrated in the figure, increasing either scale parameter results in a monotonic decrease in measured decentralization. This behavior is intuitive: the parameter dictates the behavioral similarity threshold at which distinct addresses are grouped as potential Sybils. Selecting it therefore involves a fundamental trade-off: higher values yield conservative decentralization estimates by treating insufficiently distinct addresses as potential Sybils, whereas lower values optimistically assume genuine voter independence and weaker indifference attacks.
We additionally verify in Appendix~\ref{app:hyp_sens_leins_pert} that $L_\alpha$ retains its desirable behavior under controlled perturbations across a range of $\alpha$ values.

\section{Discussion}

\paragraph{Contribution Summary.}

This work advances the measurement of DAO governance decentralization through four key contributions. First, we identify theoretical, implementation, and methodological gaps in Fábrega et al.'s VBE framework~\cite{fabrega_voting-bloc_2025}, and show that correcting their methodology reverses the reported conclusion.
Second, we formalize two desiderata for a manipulation-resistant decentralization measure---invariance to perfect clones and Lipschitz continuity---and identify a classical entropy functional operating directly on the underlying metric space that satisfies both requirements.
Third, we introduce a principled framework to embed voting addresses that accounts for eligible voting power, alongside a new data collection and estimation strategy for tracking eligible token supplies across major DAOs.
Finally, we validate these properties empirically through a controlled perturbation framework, showing that $L_\alpha$ is substantially more robust than existing baselines to both Sybil splitting and indifference diversification attacks.

\paragraph{Limitations.}

While controlled perturbations confirm the intended behavior of our measures, they do not guarantee recovery of true decentralization in live DAOs, where shifting voter pools, token transfers, delegation, and coordinated voting interact. 
First, observable data alone cannot distinguish whether similar behavioral profiles stem from a single Sybil entity or from organic preference alignment; clone-invariant measures thus provide a conservative estimate rather than an identification of hidden actors. The window size $w$ and scale parameters $\alpha$, $\varepsilon$ set where this line is drawn (Sections~\ref{sec:methodology} and~\ref{sec:sensitivity_analysis}), so scores should always be reported with their parameters and a sensitivity analysis.
Second, while instantaneous token shares prevent rotating the entire supply across addresses from masking a dictatorship, an attacker splitting its power into $k\geq2$ parts can still rotate them across many Sybil addresses that cast deliberately distinct votes while nearly empty, and vote together only when holding power; their histories then remain far apart, evading behavioral grouping. Addressing such sequential rotations requires external identity-linking primitives.
Finally, embedding addresses inactive on the current proposal as dormant discards their earlier votes; while conservative, this could be refined by reconstructing per-address voting power from on-chain transfer and delegation events.

\paragraph{Future Work.}

Several directions remain open. First, we aim to explore other continuous, clone-invariant measures, including Leinster--Cobbold diversities of order $q \neq 1$ and non-linear similarity kernels. 
Second, the quadratic memory footprint of dense similarity matrices, especially acute for high-participation DAOs such as Arbitrum, can be reduced by merging identical voting profiles beforehand---an exact operation by clone invariance---and by sparse kernels.
Third, reconstructing per-address voting power from on-chain transfer and delegation events would allow retaining the full histories of addresses inactive on the current proposal.
Lastly, extending the evaluation to a broader set of DAOs will help capture the unique institutional dynamics---such as delegation and strategic abstention---that vary across governance ecosystems.

\section*{CRediT Author Statement}

\textbf{Damien Berriaud:} Conceptualization, Methodology, Formal Analysis, Writing, Visualization, Supervision.
\textbf{Sven Bruhin:} Methodology, Formal Analysis, Software, Validation, Investigation, Writing - Original Draft, Visualization.
\textbf{Roger Wattenhofer:} Supervision, Funding Acquisition

\bibliographystyle{ACM-Reference-Format}
\bibliography{references}

\appendix

\section{Proofs of the Theoretical Results}\label{app:proof}

This section collects the proofs of the theoretical claims omitted from the main text for lack of space.

\begin{replemma}{lem:epsilon-invariant-to-perfect-clones}
For any $\varepsilon\geq 0$, the metric entropy $ H_\varepsilon$ is invariant to perfect clones.
\end{replemma}

\begin{proof}
Fix $x_0\in X$ and a perfect-clone split, and let \linebreak
$K=\{x_0,x_1,\dots,x_m\}\subseteq\tilde X$ denote $x_0$ together with its clones, carrying total mass $p_{x_0}$. Since $d(x_0,x_k)=0$, the triangle inequality gives $d(x_k,z)=d(x_0,z)$ for all $z\in X\setminus\{x_0\}$ and $d(x_k,x_l)=0$ for all $k,l$: any $\varepsilon$-ball contains either all of $K$ or none of it, and balls centered at any clone coincide with $B_\varepsilon(x_0)$ outside $K$.

We first show $H_\varepsilon(d,\tilde X,\tilde p)\leq H_\varepsilon(d,X,p)$. Indeed, given $\mathcal P\in\Pi_\varepsilon(X)$, replacing $x_0$ by $K$ within its block yields a partition of $\tilde X$ that is still $\varepsilon$-acceptable and has identical block masses, hence identical entropy.

We next prove $H_\varepsilon(d,X,p)\le H_\varepsilon(d,\tilde X,\tilde p)$. Let $\tilde{\mathcal P}\in\Pi_\varepsilon(\tilde X)$, and suppose clones lie in two distinct blocks $C, C'$ with $\tilde p(C)\ge\tilde p(C')$. Moving all clones of $C'$ into $C$ preserves $\varepsilon$-acceptability: $C'$ only loses points, and the ball containing $C$ already contains a clone, hence all of $K$. Writing $h(t):=-t\log_2 t$, for masses $u\ge v$ the map $t\mapsto h(u+t)+h(v-t)$ has derivative $\log_2\frac{v-t}{u+t}\le0$ on $[0,v]$, so moving mass from a lighter block into a heavier one never increases entropy. Repeating this step until all clones share a single block yields a partition of $\tilde X$ with entropy at most $H(\tilde{\mathcal P})$. Finally, replacing $K$ by $x_0$ in that block gives a partition of $X$ with the same block masses, which is still $\varepsilon$-acceptable since balls centered at a clone coincide with $B_\varepsilon(x_0)$ on $X$. Taking the infimum over $\tilde{\mathcal P}$ thus concludes the proof.
\end{proof}

Having established clone invariance, we now show with a simple example that $H_\varepsilon$ is not even continuous, and thus cannot satisfy the stronger property of Definition~\ref{def:lipschitz_continuity}.

\begin{lemma}
\label{prop:epsilon-not-lipschitz}
For any $\varepsilon>0$, metric entropy $H_\varepsilon$ is not continuous.
\end{lemma}
\begin{proof}
Consider $X=\{x,y\}\subseteq\mathbb{R}$ with $x=0$, $y=\varepsilon$, $p_x=p_y=1/2$, and $d(a,b)=|a-b|$. Since $d(x,y)=\varepsilon$, the single block $\{x,y\}\subseteq B_\varepsilon(x)$ is $\varepsilon$-acceptable, so $H_\varepsilon(d,X,p)=0$.
For any $\delta>0$, moving $x$ to $\tilde x=-\delta$ gives $d(\tilde x,y)=\varepsilon+\delta>\varepsilon$, so the only $\varepsilon$-acceptable partition of $\tilde X=\{\tilde x,y\}$ consists of singletons, and $H_\varepsilon(d,\tilde X,p)=1$. An arbitrarily small perturbation thus changes $H_\varepsilon$ by $1$.
\end{proof}

In contrast, Leinster entropy $L_\alpha$ satisfies both desired properties, as we now prove.

\begin{replemma}{lem:leinster_entropy}
Metric entropy $L_\alpha$ is invariant to perfect clones and $\tfrac{2N}{\ln2\sqrt{\alpha w}}$-Lipschitz continuous.
Moreover, for any $\varepsilon\ge 0$, let $N_\varepsilon(X) := \min_{\mathcal P\in\Pi_\varepsilon(X)} |\mathcal P|$ denote the $\varepsilon$-covering number of $X$. Then, for any $\tilde X$  with $\delta:=\max_{i}d(x_i,\tilde x_i) < \tfrac{\sqrt{\alpha w}}{2}-\varepsilon$, we have
$$\big|L_\alpha(d,X,p)-L_\alpha(d,\tilde X,p)\big| \le \frac{2\,N_\varepsilon(X)}{\ln 2\,\big(\sqrt{\alpha w}-2\varepsilon-2\delta\big)}\,\delta .$$
\end{replemma}

\begin{figure*}[tbp]
    \centering
    \pgfplotsset{
      daoA/.style={only marks, mark=*,         mark size=0.8pt, opacity=0.6, color=plotBlue},
      daoB/.style={only marks, mark=square*,    mark size=0.8pt, opacity=0.6, color=plotOrange},
      daoC/.style={only marks, mark=triangle*,  mark size=0.8pt, opacity=0.6, color=plotGreen},
      daoD/.style={only marks, mark=diamond*,   mark size=0.8pt, opacity=0.6, color=plotRed},
      daoE/.style={only marks, mark=pentagon*,  mark size=0.8pt, opacity=0.6, color=plotPurple},
      daoF/.style={only marks, mark=otimes*,    mark size=0.8pt, opacity=0.6, color=plotCyan},
    }
    \newcommand{\scatterpanel}[1]{%
      \foreach \i/\s in {0/daoA,1/daoB,2/daoC,3/daoD,4/daoE,5/daoF}{%
        \edef\tmp{\noexpand\addplot[\s, forget plot] table[col sep=comma, x=x, y=y,
          restrict expr to domain={\noexpand\thisrow{dao_plot_index}}{\i:\i}]
          {figures/data/#1};}\tmp
      }%
    }
    \begin{tikzpicture}
    \begin{groupplot}[
      group style={group size=3 by 2, horizontal sep=1.2cm, vertical sep=0.77cm},
      width=0.31\textwidth, height=0.21\textwidth,
      xmin=0, ymin=0, enlargelimits=false,
      grid=major, major grid style={draw=gray!25}, tick align=inside,
      tick label style={font=\scriptsize}, label style={font=\footnotesize},
      xlabel={$L_\alpha$}, xlabel style={yshift=0.15cm},
      unbounded coords=discard,
      legend columns=1, legend cell align=left,
      legend style={draw=none, fill=none, font=\footnotesize, row sep=2pt},
      legend image post style={mark size=1.6pt, opacity=1},
    ]
    \nextgroupplot[ylabel={$\widehat{H}_{\varepsilon}$},
      legend to name=daolegend]
    \scatterpanel{scatter_leinster_vs_epsilon_all.csv}
    \addlegendimage{daoA}\addlegendentry{Aave}
    \addlegendimage{daoB}\addlegendentry{Arbitrum}
    \addlegendimage{daoC}\addlegendentry{Compound}
    \addlegendimage{daoD}\addlegendentry{ENS}
    \addlegendimage{daoE}\addlegendentry{Nouns}
    \addlegendimage{daoF}\addlegendentry{Uniswap}
    \nextgroupplot[ylabel={$H_\mathrm{Sha}^\mathrm{tok}$}]
    \scatterpanel{scatter_leinster_vs_vbe_shannon_all.csv}
    \nextgroupplot[ylabel={$H_\mathrm{Sha}^\mathrm{add}$}]
    \scatterpanel{scatter_leinster_vs_vbe_shannon_unweighted_all.csv}
    \nextgroupplot[ylabel={Gini}]
    \scatterpanel{scatter_leinster_vs_gini_all.csv}
    \nextgroupplot[ylabel={Nakamoto}]
    \scatterpanel{scatter_leinster_vs_nakamoto_50_all.csv}
    \nextgroupplot[ylabel={HHI}]
    \scatterpanel{scatter_leinster_vs_hhi_all.csv}
    \end{groupplot}
    \node[anchor=east] at ($(group c1r1.south west)!0.5!(group c1r2.north west)+(-1.0cm,0)$) {\pgfplotslegendfromname{daolegend}};
    \end{tikzpicture}

    \vspace{2pt}
    {\scriptsize
    \setlength{\tabcolsep}{3.5pt}
    \begin{tabular}{@{}lrcccccc@{}}
    \toprule
    DAO & $n$ & $\widehat{H}_{\varepsilon}$ &  $H_\mathrm{Sha}^\mathrm{tok}$ &  $H_\mathrm{Sha}^\mathrm{add}$ &  Gini &  Nakamoto &  HHI \\
    \midrule
    Aave & 401 & 0.90 {\tiny[0.87, 0.93]} & 0.74 {\tiny[0.67, 0.81]} & 0.14 {\tiny[0.01, 0.25]} & 0.00 {\tiny[$-$0.16, 0.11]} & 0.37 {\tiny[0.27, 0.50]} & $-$0.42 {\tiny[$-$0.57, $-$0.30]} \\
    Arbitrum & 75 & 0.98 {\tiny[0.97, 0.99]} & 0.80 {\tiny[0.56, 0.90]} & $-$0.25 {\tiny[$-$0.47, $-$0.05]} & $-$0.01 {\tiny[$-$0.36, 0.44]} & 0.82 {\tiny[0.77, 0.92]} & $-$0.82 {\tiny[$-$0.92, $-$0.71]} \\
    Compound & 479 & 0.95 {\tiny[0.92, 0.96]} & 0.69 {\tiny[0.60, 0.75]} & 0.04 {\tiny[$-$0.12, 0.15]} & 0.15 {\tiny[$-$0.02, 0.27]} & 0.11 {\tiny[$-$0.03, 0.29]} & $-$0.19 {\tiny[$-$0.37, $-$0.05]} \\
    ENS & 57 & 0.94 {\tiny[0.78, 0.97]} & 0.86 {\tiny[0.50, 0.95]} & $-$0.19 {\tiny[$-$0.43, 0.15]} & 0.09 {\tiny[$-$0.44, 0.32]} & 0.63 {\tiny[0.31, 0.77]} & $-$0.65 {\tiny[$-$0.81, $-$0.40]} \\
    Nouns & 869 & 0.98 {\tiny[0.97, 0.99]} & 0.84 {\tiny[0.80, 0.87]} & 0.03 {\tiny[$-$0.10, 0.14]} & 0.25 {\tiny[0.13, 0.37]} & 0.48 {\tiny[0.36, 0.59]} & $-$0.60 {\tiny[$-$0.70, $-$0.51]} \\
    Uniswap & 67 & 0.78 {\tiny[0.71, 0.94]} & 0.54 {\tiny[0.44, 0.76]} & $-$0.28 {\tiny[$-$0.50, $-$0.13]} & 0.23 {\tiny[$-$0.07, 0.36]} & 0.04 {\tiny[$-$0.11, 0.41]} & $-$0.11 {\tiny[$-$0.50, 0.03]} \\
    \bottomrule
    \end{tabular}}
    \caption{Relationships between Leinster entropy $L_\alpha$ and alternative decentralization measures across proposal windows of six DAOs, with per-DAO Spearman rank correlations $\rho$ and 95\% moving-block bootstrap intervals (blocks of $10$ consecutive windows, $2{,}000$ resamples), which account for the overlap between consecutive windows; $n$ is the number of windows. Top row: $\widehat H_\varepsilon$ and the token- and address-weighted VBE baselines; bottom row: the identity-centric baselines Gini, Nakamoto, and HHI.}
    \Description{Six scatter plots in two rows of Leinster entropy (x-axis) against epsilon-radius entropy, token-weighted VBE, address-weighted VBE, Gini, Nakamoto coefficient and HHI, with points colored by DAO, followed by a table of per-DAO Spearman correlations. Epsilon-radius entropy and token-weighted VBE increase almost linearly with Leinster entropy; HHI decreases; address-weighted VBE and Gini show little relation.}
    \label{fig:entropy-correlation-scatterplots}
\end{figure*}

\begin{proof}
Throughout, we write $Z_{ij}=g(d(x_i,x_j))$ with $g(t):=\max\{0,\,1-t/\sqrt{\alpha w}\}$, and define $q_i:=(Zp)_i=\sum_j Z_{ij}p_j$.

\emph{Invariance to perfect clones.} Consider a perfect-clone split of $x_0\in X$, let $K=\{x_0,\dots,x_m\}\subseteq\tilde X$ denote $x_0$ together with its clones, and $Y:=X\setminus\{x_0\}$. As in the proof of Lemma~\ref{lem:epsilon-invariant-to-perfect-clones}, every element of $K$ is at distance $d(x_0,z)$ from any $z\in Y$ and at distance $0$ from the rest of $K$, so the corresponding similarities are $Z_{x_0z}$ and $1$, respectively. Since $\tilde p(K)=p_{x_0}$, it follows that
\begin{equation*}
    \begin{aligned}
        \tilde q_y&=\sum_{z\in Y}Z_{yz}p_z+Z_{yx_0}\,\tilde p(K)=q_y \quad (y\in Y), \\
\tilde q_k &=\sum_{z\in Y}Z_{x_0z}p_z+\tilde p(K)=q_{x_0}\quad(k\in K).
    \end{aligned}
\end{equation*}
Hence we get
\begin{equation*}
    \begin{aligned}
        L_\alpha(d,\tilde X,\tilde p)
        &=-\sum_{y\in Y}p_y\log_2 q_y-\sum_{k\in K}\tilde p_k\log_2 q_{x_0},\\
        &=-\sum_{y\in Y}p_y\log_2 q_y-p_{x_0}\log_2 q_{x_0}
        =L_\alpha(d,X,p).
    \end{aligned}
\end{equation*}

\emph{Lipschitz continuity.} Let $X=\{x_i\}_{i=1}^N$ and $\tilde X=\{\tilde x_i\}_{i=1}^N$ share the distribution $p$, with $d(x_i,\tilde x_i)\le\delta$ for all $i$. Since $g$ is $1/\sqrt{\alpha w}$-Lipschitz and $|d(x_i,x_j)-d(\tilde x_i,\tilde x_j)|\le 2\delta$ by the triangle inequality, we get $|Z_{ij}-\tilde Z_{ij}|\leq 2\delta/\sqrt{\alpha w}$, hence $|q_i-\tilde q_i|\le\sum_j|Z_{ij}-\tilde Z_{ij}|\,p_j\leq 2\delta/\sqrt{\alpha w}$.
Moreover, since $Z_{ii}=1$ and $Z_{ij}\ge0$, we have $q_i,\tilde q_i\ge p_i$. 
For $p_i>0$, both $q_i,\tilde q_i\ge p_i$, so $\log_2$ has derivative at most $1/(p_i\ln 2)$ on the interval between them. By the mean value theorem, we have
\begin{equation}\label{equ:lipschitz_mean_value}
    p_i\,|\log_2 q_i-\log_2\tilde q_i| \le p_i\cdot\frac{|q_i-\tilde q_i|}{p_i\ln 2} \leq  \frac{2\delta}{\ln 2\sqrt{\alpha w}}.
\end{equation}
Summing over $i\in[N]$, we finally get
$$\big|L_\alpha(d,X,p)-L_\alpha(d,\tilde X,p)\big|\le\sum_{i=1}^N p_i\,|\log_2 q_i-\log_2\tilde q_i|\le\frac{2N}{\ln2\sqrt{\alpha w}}\,\delta. $$

\emph{Covering-number bound.} Fix $\varepsilon\ge0$ and an $\varepsilon$-acceptable partition $\mathcal P$ of $X$ with $|\mathcal P|=N_\varepsilon(X)$, and write $C(i)\in\mathcal P$ for the block containing $x_i$. Each block lies in some ball $B_\varepsilon(x)$, so any $x_i,x_j$ in the same block satisfy $d(x_i,x_j)\le 2\varepsilon$, and by the triangle inequality $d(\tilde x_i,\tilde x_j)\le 2\varepsilon+2\delta$. Since $g$ is non-increasing and $Z_{ij},\tilde Z_{ij}\ge 0$, restricting the sums defining $q_i$ and $\tilde q_i$ to $C(i)$ yields
$$\min\{q_i,\tilde q_i\}\;\ge\; c\,p(C(i)), \qquad c := 1-\frac{2\varepsilon+2\delta}{\sqrt{\alpha w}} > 0 .$$
Using this lower bound instead of $p_i$ in Equation~\eqref{equ:lipschitz_mean_value}
gives
$$p_i\,|\log_2 q_i-\log_2\tilde q_i| \;\le\; \frac{p_i}{c\,p(C(i))}\cdot\frac{2\delta}{\ln 2\sqrt{\alpha w}} .$$
Summing over $i$ block by block, each block contributes \newline$\sum_{i\in C}p_i/p(C)=1$, hence
$$\big|L_\alpha(d,X,p)-L_\alpha(d,\tilde X,p)\big| \;\le\; \frac{N_\varepsilon(X)}{c}\cdot\frac{2\delta}{\ln 2\sqrt{\alpha w}}.$$
\end{proof}

\section{Additional Experimental Results}
This appendix complements Section~\ref{sec:experiments} with correlations between measures, their temporal evolution, and a further sensitivity study.

\subsection{Relationship Between Decentralization Measures}
\label{sec:measure-relationships}

\begin{figure*}[tbp]
\centering
\newcommand{\tspanel}[1]{%
  \addplot[solid, color=plotBlue, forget plot]   table[col sep=comma, x=window_index, y=leinster_entropy]{figures/data/#1_timeseries_raw.csv};
  \addplot[solid, color=plotGreen, forget plot]  table[col sep=comma, x=window_index, y=epsilon_entropy]{figures/data/#1_timeseries_raw.csv};
  \addplot[solid, color=plotOrange, forget plot] table[col sep=comma, x=window_index, y=vbe_shannon_entropy_unweighted]{figures/data/#1_timeseries_raw.csv};
  \addplot[solid, color=plotRed, forget plot]    table[col sep=comma, x=window_index, y=vbe_shannon_entropy]{figures/data/#1_timeseries_raw.csv};
}
\begin{tikzpicture}
\begin{groupplot}[
  group style={group size=3 by 2, horizontal sep=0.8cm, vertical sep=1.0cm, ylabels at=edge left, xlabels at=edge bottom},
  width=0.335\textwidth, height=0.21\textwidth,
  xmin=1, ymin=0,
  xlabel={Window index}, ylabel={Entropy},
  xlabel style={yshift=0.15cm}, label style={font=\footnotesize},
  tick label style={font=\scriptsize}, title style={font=\footnotesize, yshift=-0.15cm},
  grid=major, major grid style={draw=gray!25}, tick align=inside,
  every axis plot/.append style={line width=0.6pt},
  legend columns=1,
  legend style={draw=none, fill=none, font=\footnotesize, row sep=2pt},
]
\nextgroupplot[title={Aave}, xmax=405, legend to name=tslegend]
\tspanel{aave/aave}
\addlegendimage{solid, line width=0.6pt, color=plotBlue}\addlegendentry{$L_\alpha$}
\addlegendimage{solid, line width=0.6pt, color=plotGreen}\addlegendentry{$\widehat H_{\varepsilon}$}
\addlegendimage{solid, line width=0.6pt, color=plotOrange}\addlegendentry{$H_{\mathrm{Sha}}^{\mathrm{add}}$}
\addlegendimage{solid, line width=0.6pt, color=plotRed}\addlegendentry{$H_{\mathrm{Sha}}^{\mathrm{tok}}$}
\nextgroupplot[title={Compound}, xmax=482]  \tspanel{compound/compound}
\nextgroupplot[title={Nouns}, xmax=869]     \tspanel{nouns/nouns}
\nextgroupplot[title={ENS}, xmax=57]        \tspanel{ens/ens}
\nextgroupplot[title={Uniswap}, xmax=68]    \tspanel{uniswap/uniswap}
\nextgroupplot[title={Arbitrum}, xmax=76]   \tspanel{arbitrum/arbitrum}
\end{groupplot}
\node[anchor=east] at ($(group c1r1.south west)!0.5!(group c1r2.north west)+(-1.0cm,0)$) {\pgfplotslegendfromname{tslegend}};
\end{tikzpicture}
\caption{Temporal evolution of decentralization across consecutive proposal windows for the six DAOs (top: long-running DAOs; bottom: DAOs with fewer proposals), measured by Leinster entropy $L_\alpha$, $\varepsilon$-radius entropy $\widehat H_\varepsilon$, and the address- and token-weighted VBE baselines $H_{\mathrm{Sha}}^{\mathrm{add}}$ and $H_{\mathrm{Sha}}^{\mathrm{tok}}$. Horizontal axes differ across DAOs, reflecting their numbers of proposals.}
\Description{Six line charts in two rows, one per DAO, with long-running Aave, Compound and Nouns on top and ENS, Uniswap and Arbitrum below, plotting entropy against proposal window index for four measures: Leinster entropy, epsilon-radius entropy, address-weighted VBE and token-weighted VBE. Leinster and epsilon-radius entropy track each other closely and move together with token-weighted VBE, while address-weighted VBE follows a distinct, generally higher trajectory.}
\label{fig:timeseries-comparison}
\end{figure*}
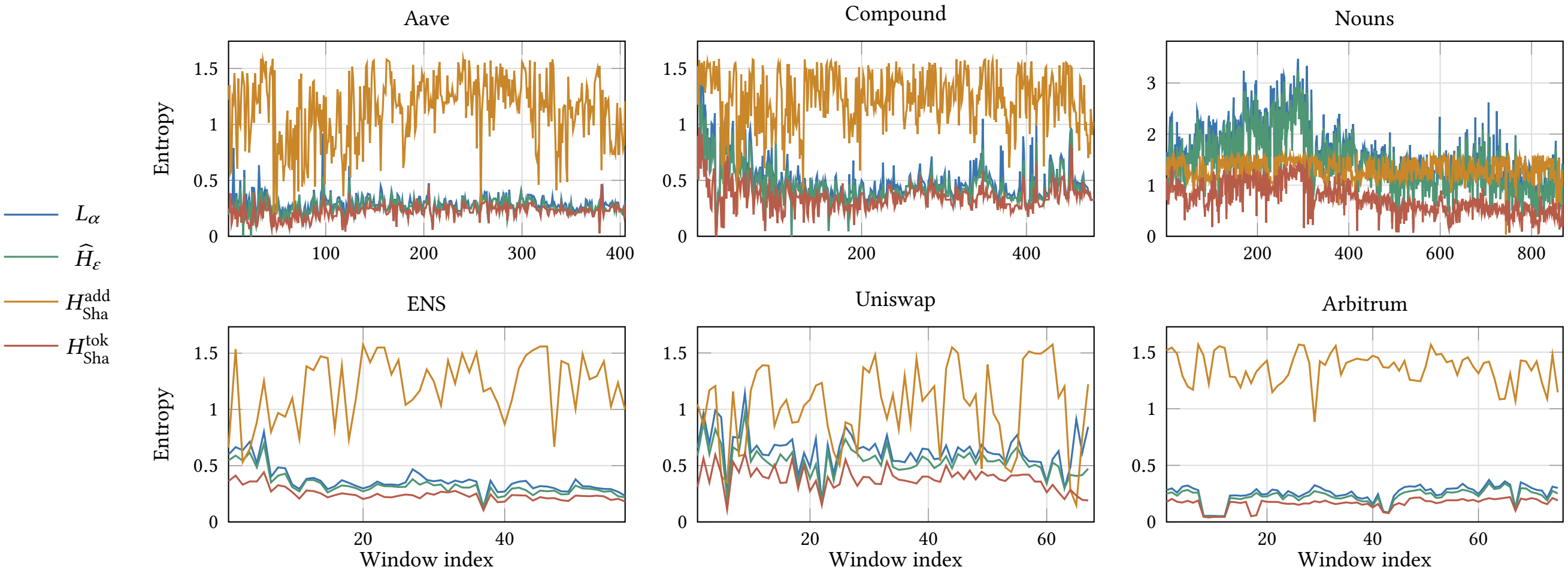

To quantify the qualitative insights from Table~\ref{tab:evaluation-summary}, Figure~\ref{fig:entropy-correlation-scatterplots} plots $\widehat{H}_{\varepsilon}$, $H_\mathrm{Sha}^\mathrm{tok}$, $H_\mathrm{Sha}^\mathrm{add}$, the Gini coefficient, the Nakamoto coefficient, and the Herfindahl--Hirschman Index (HHI) against Leinster entropy $L_\alpha$ across proposal windows, and reports per-DAO Spearman rank correlations $\rho$. Since consecutive windows share $w-1$ proposals, they are not independent; we thus report 95\% moving-block bootstrap intervals~\cite{kunsch_jackknife_1989} instead of significance tests, resampling blocks of $10$ consecutive windows with replacement into series of the original length and recomputing $\rho$ over $2{,}000$ resamples.

Both $\widehat{H}_{\varepsilon}$ and $H_\mathrm{Sha}^\mathrm{tok}$ correlate strongly with $L_\alpha$ in every DAO: $\widehat{H}_{\varepsilon}$ consistently ($\rho\in[0.78,0.98]$), $H_\mathrm{Sha}^\mathrm{tok}$ more weakly and DAO-dependently ($[0.54,0.86]$). In contrast, $H_\mathrm{Sha}^\mathrm{add}$ is essentially uncorrelated with $L_\alpha$, even negatively for Arbitrum and Uniswap, illustrating how weighting clusters by address counts rather than voting power changes VBE's behavior.

The identity-centric baselines agree less. Gini is largely unrelated to $L_\alpha$, with intervals including zero for all DAOs but Nouns. Nakamoto correlates positively, strongly for Arbitrum and ENS but negligibly for Compound and Uniswap. HHI, where larger values mean more concentration, correlates negatively throughout, from weakly (Uniswap, Compound) to strongly (Arbitrum).

\subsection{Temporal Evolution of Decentralization}\label{app:temporal_evol}

Beyond the averages of Table~\ref{tab:evaluation-summary}, decentralization fluctuates substantially across windows (Figure~\ref{fig:timeseries-comparison}). $L_\alpha$ and $\widehat H_\varepsilon$ move closely together, and $H_{\mathrm{Sha}}^{\mathrm{tok}}$ follows a similar but lower trajectory, all three capturing the same shifts, e.g., the rise and drop in Nouns around windows 200--300. In contrast, $H_{\mathrm{Sha}}^{\mathrm{add}}$ fluctuates strongly and largely independently, often near its ceiling of $\log_2 3\approx1.58$ bits: with $k=3$ clusters, both VBE baselines are capped, whereas $L_\alpha$ and $\widehat H_\varepsilon$ reach about $3$ bits in Nouns. Differences between the measures thus persist not only in their averages, but also in how they respond to changes in voting behavior.

\subsection{Hyperparameter Sensitivity of Leinster Entropy for Controlled Perturbations}\label{app:hyp_sens_leins_pert}

\begin{figure}[tbh]
    \centering
\begin{tikzpicture}
\begin{axis}[
    width=0.85\linewidth,
    height=0.58\linewidth,
    xlabel={Perturbation intensity},
    ylabel={Relative change},
    xmin=0, xmax=1,
    grid=major,
    major grid style={draw=gray!25},
    tick align=inside,
    legend pos=south west,
    legend cell align={left},
    legend style={draw=none, fill=none, font=\tiny},
    legend columns=2,
    yticklabel={\pgfmathparse{100*\tick}\pgfmathprintnumber[fixed,precision=0]{\pgfmathresult}\%},
    every axis plot/.append style={line width=0.8pt},
]

\addplot[black, dashed, forget plot] coordinates {(0,0) (1,0)};

\addplot[
    plotBlue, solid,
    mark=*, mark size=1.4pt,
    mark options={draw=none, fill=plotBlue},
    forget plot
]
table[col sep=comma, x=frac, y=mean]
{figures/data/arbitrum/arb_a_0p1_leinster_normalized_sybil.csv};

\addplot[
    plotOrange, solid,
    mark=square*, mark size=1.4pt,
    mark options={draw=none, fill=plotOrange},
    forget plot
]
table[col sep=comma, x=frac, y=mean]
{figures/data/arbitrum/arb_a_0p1_leinster_normalized_apathy.csv};

\addplot[
    plotGreen, solid,
    mark=triangle*, mark size=1.6pt,
    mark options={draw=none, fill=plotGreen},
    forget plot
]
table[col sep=comma, x=frac, y=mean]
{figures/data/arbitrum/arb_a_0p1_leinster_normalized_herding.csv};


\addplot[
    plotBlue, dashed,
    mark=*, mark size=1.4pt,
    mark options={draw=none, fill=plotBlue},
    forget plot
]
table[col sep=comma, x=frac, y=mean]
{figures/data/arbitrum/arb_a_0p3_leinster_normalized_sybil.csv};

\addplot[
    plotOrange, dashed,
    mark=square*, mark size=1.4pt,
    mark options={draw=none, fill=plotOrange},
    forget plot
]
table[col sep=comma, x=frac, y=mean]
{figures/data/arbitrum/arb_a_0p3_leinster_normalized_apathy.csv};

\addplot[
    plotGreen, dashed,
    mark=triangle*, mark size=1.6pt,
    mark options={draw=none, fill=plotGreen},
    forget plot
]
table[col sep=comma, x=frac, y=mean]
{figures/data/arbitrum/arb_a_0p3_leinster_normalized_herding.csv};


\addplot[
    plotBlue, dash dot,
    mark=*, mark size=1.4pt,
    mark options={draw=none, fill=plotBlue},
    forget plot
]
table[col sep=comma, x=frac, y=mean]
{figures/data/arbitrum/arb_a_0p5_leinster_normalized_sybil.csv};

\addplot[
    plotOrange, dash dot,
    mark=square*, mark size=1.4pt,
    mark options={draw=none, fill=plotOrange},
    forget plot
]
table[col sep=comma, x=frac, y=mean]
{figures/data/arbitrum/arb_a_0p5_leinster_normalized_apathy.csv};

\addplot[
    plotGreen, dash dot,
    mark=triangle*, mark size=1.6pt,
    mark options={draw=none, fill=plotGreen},
    forget plot
]
table[col sep=comma, x=frac, y=mean]
{figures/data/arbitrum/arb_a_0p5_leinster_normalized_herding.csv};


\addplot[
    plotBlue, dash pattern=on 4pt off 1.5pt on 1pt off 1.5pt,
    mark=*, mark size=1.4pt,
    mark options={draw=none, fill=plotBlue},
    forget plot
]
table[col sep=comma, x=frac, y=mean]
{figures/data/arbitrum/arb_a_0p7_leinster_normalized_sybil.csv};

\addplot[
    plotOrange, dash pattern=on 4pt off 1.5pt on 1pt off 1.5pt,
    mark=square*, mark size=1.4pt,
    mark options={draw=none, fill=plotOrange},
    forget plot
]
table[col sep=comma, x=frac, y=mean]
{figures/data/arbitrum/arb_a_0p7_leinster_normalized_apathy.csv};

\addplot[
    plotGreen, dash pattern=on 4pt off 1.5pt on 1pt off 1.5pt,
    mark=triangle*, mark size=1.6pt,
    mark options={draw=none, fill=plotGreen},
    forget plot
]
table[col sep=comma, x=frac, y=mean]
{figures/data/arbitrum/arb_a_0p7_leinster_normalized_herding.csv};


\addplot[
    plotBlue, dotted,
    mark=*, mark size=1.4pt,
    mark options={draw=none, fill=plotBlue},
    forget plot
]
table[col sep=comma, x=frac, y=mean]
{figures/data/arbitrum/arb_a_1_leinster_normalized_sybil.csv};

\addplot[
    plotOrange, dotted,
    mark=square*, mark size=1.4pt,
    mark options={draw=none, fill=plotOrange},
    forget plot
]
table[col sep=comma, x=frac, y=mean]
{figures/data/arbitrum/arb_a_1_leinster_normalized_apathy.csv};

\addplot[
    plotGreen, dotted,
    mark=triangle*, mark size=1.6pt,
    mark options={draw=none, fill=plotGreen},
    forget plot
]
table[col sep=comma, x=frac, y=mean]
{figures/data/arbitrum/arb_a_1_leinster_normalized_herding.csv};

\addlegendimage{plotBlue, solid, mark=*, mark size=1.4pt, mark options={draw=none, fill=plotBlue}}
\addlegendentry{Sybil splitting}
\addlegendimage{plotOrange, solid, mark=square*, mark size=1.4pt, mark options={draw=none, fill=plotOrange}}
\addlegendentry{Apathy}
\addlegendimage{plotGreen, solid, mark=triangle*, mark size=1.6pt, mark options={draw=none, fill=plotGreen}}
\addlegendentry{Herding}
\addlegendimage{black, solid}
\addlegendentry{$\alpha=0.1$}
\addlegendimage{black, dashed}
\addlegendentry{$\alpha=0.3$}
\addlegendimage{black, dash dot}
\addlegendentry{$\alpha=0.5$}
\addlegendimage{black, dash pattern=on 4pt off 1.5pt on 1pt off 1.5pt}
\addlegendentry{$\alpha=0.7$}
\addlegendimage{black, dotted}
\addlegendentry{$\alpha=1$}

\end{axis}
\end{tikzpicture}
    \caption{Average relative change in $L_\alpha$ under Sybil splitting, apathy, and herding perturbations of increasing strength on Arbitrum, for kernel scales $\alpha\in\{0.1,0.3,0.5,0.7, 1\}$.}
    \Description{Line chart of relative change in Leinster entropy on Arbitrum versus perturbation intensity f from 0 to 1, with colors and markers for Sybil splitting (blue circles), apathy (orange squares) and herding (green triangles), and line styles for kernel scales alpha from 0.1 to 1. Sybil splitting stays at 0 percent for all alpha. Apathy decreases linearly to minus 100 percent at f equal to 1, with nearly identical curves for all alpha. Herding decreases for small alpha, reaching about minus 35 percent at alpha equal to 0.1, with weaker decreases as alpha grows, and slightly increases, by about 5 percent, at alpha equal to 1.}
    \label{fig:arb_leinster_perturbations_sensitivity}
\end{figure}
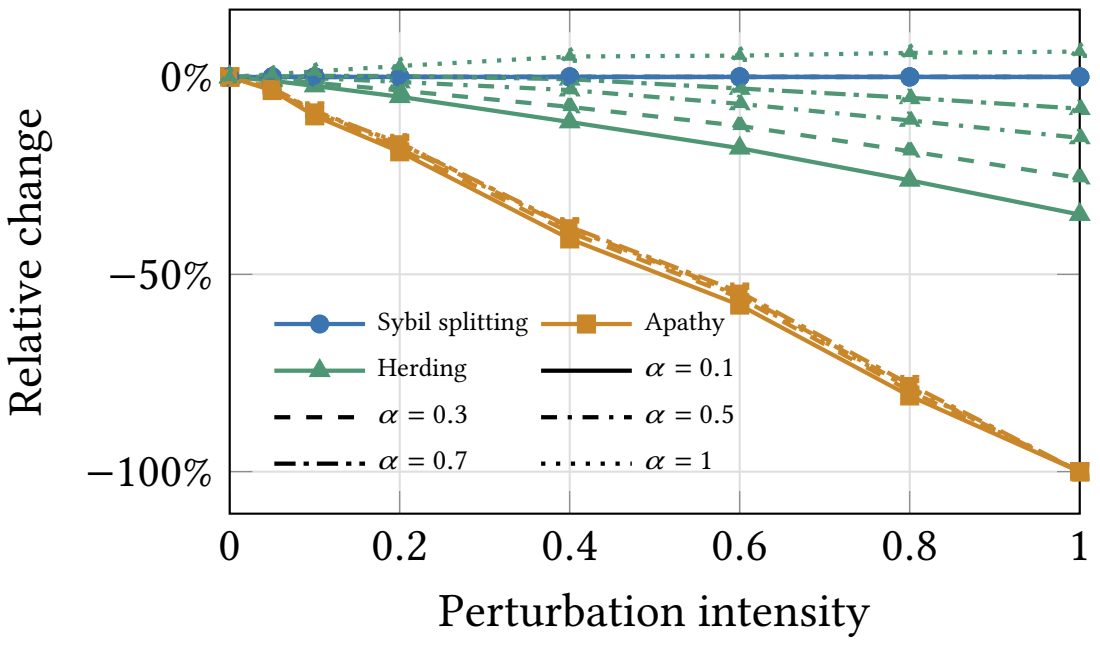

To verify that the favorable behavior of $L_\alpha$ under controlled perturbations (Section~\ref{sec:controlled_perturbation_evaluation}) does not hinge on the default $\alpha=0.2$, we repeat the Sybil splitting, apathy, and herding experiments on Arbitrum for $\alpha\in\{0.1, 0.3, 0.5, 0.7, 1\}$. As shown in Figure~\ref{fig:arb_leinster_perturbations_sensitivity}, Sybil splitting leaves $L_\alpha$ unchanged for all $\alpha$, as guaranteed by Lemma~\ref{lem:leinster_entropy}, and apathy induces a monotonic decrease.

The only exception is herding at $\alpha=1$, which yields a small increase. This value sets the zero-similarity radius to $\sqrt{\alpha w}=\sqrt{10}$, the maximum possible distance, so active addresses with sparse histories remain substantially similar to the dominant inactive mass. Herding makes them copy the largest active voter, moving them away from that mass and lowering its effective mass $(Z^\alpha p)$, which increases entropy despite the higher concentration of active voting power. This suggests that overly large kernel scales blur the distinction between rare participation and inactivity, further motivating moderate values such as our default.

\section{Determination of Eligible Voting Supply}\label{sec:per_dao_eligible_voting_supply}

For all DAOs, we estimate the eligible voting supply at each proposal by starting from the token's total supply and subtracting balances held in structurally non-circulating smart contracts---treasuries, vesting and timelock contracts, reward reserves, and burn addresses---tracked through their token inflows and outflows. These balances represent protocol-controlled or locked funds rather than independently mobilizable voting power. We deliberately ignore each DAO's own quorum rule, which may rely on a fixed threshold or a protocol-specific adjustment, to keep the estimate comparable across DAOs. Externally owned accounts and multisignature wallets are never excluded, even when off-chain sources associate them with founders, contributors, or vesting schedules: they are not programmatically prevented from voting, and excluding them would require unverifiable assumptions. The result is a conservative, reproducible estimate of the supply available for governance. Excluded addresses (Table~\ref{tab:excluded_wallets}) were identified from each project's documentation and public data from CoinMarketCap~\cite{coinmarketcap_cryptocurrency_nodate} or Etherscan, followed by on-chain verification. 
All addresses refer to Ethereum mainnet, except Arbitrum contracts on Arbitrum One; token contracts are linked here for reference: \href{https://etherscan.io/token/0x1f9840a85d5af5bf1d1762f925bdaddc4201f984}{UNI}, \href{https://etherscan.io/address/0xc00e94cb662c3520282e6f5717214004a7f26888}{COMP}, \href{https://etherscan.io/token/0x7fc66500c84a76ad7e9c93437bfc5ac33e2ddae9}{AAVE}, \href{https://etherscan.io/address/0xc18360217d8f7ab5e7c516566761ea12ce7f9d72}{ENS}, \href{https://arbiscan.io/token/0x912ce59144191c1204e64559fe8253a0e49e6548}{ARB}.

\paragraph{Uniswap, Compound, ENS} All three use fixed quorum thresholds; we start from total supplies of 1 billion UNI, 10 million COMP, and 100 million ENS, respectively.

\paragraph{Aave.} We start from the fixed supply of 16 million AAVE. The LEND-to-AAVE migrator is excluded since it holds tokens reserved for converting legacy LEND. AAVE staked as stkAAVE, which votes under Governance V2~\cite{aave_governance_v2_docs}, and AAVE deposited in the lending pool, which depositors can withdraw to vote, both remain eligible. The analysis is restricted to Aave Governance V2.

\paragraph{Nouns.} Governance relies on ERC-721 tokens (one Noun, one vote) that are minted continuously~\cite{nounswtf_nouns_nodate}, and forks alter the votable supply~\cite{nouns_fork_ragequit}. Following the DAO's own \href{https://etherscan.io/address/0xdD1492570beb290a2f309541e1fDdcaAA3f00B61}{\texttt{adjustedTotalSupply()}}, the eligible supply is the cumulative number of minted Nouns minus those held in the treasuries and the fork escrow.

\paragraph{Arbitrum.} We start from the 10 billion ARB supply. Arbitrum's governor natively subtracts voting power delegated to a designated \emph{Exclude Address}, to which the \href{https://arbiscan.io/address/0x9f43ab02cacc8e709b05936a92dc85b76d1523c4}{treasury wallet} delegates, as recognized by the \href{https://arbiscan.io/address/0x46af4edfdb689c30560d11052056d603d05b5ae0}{governor}.
We do not adopt this mechanism: besides breaking cross-DAO consistency, any holder could delegate to that address to temporarily hide its power from the eligible supply, then re-delegate to dominate a vote. We thus apply the same balance-based approach as for other DAOs.

\begin{table}[htbp]
    \centering
    \caption{Smart Contracts Excluded from the Eligible Voting Supply.}
    \footnotesize
    \setlength{\tabcolsep}{1pt}
    \begin{tabular}{@{}lll@{}}
        \toprule
        \textbf{DAO} & \textbf{Label} & \textbf{Address} \\
        \midrule
        \multirow{7}{*}{Uniswap} & Gov.\ Treasury & \texttt{0x1a9c8182c09f50c8318d769245bea52c32be35bc} \\
         & Treasury Vesting 1 & \texttt{0x4750c43867ef5f89869132eccf19b9b6c4286e1a} \\
         & Treasury Vesting 2 & \texttt{0xe3953d9d317b834592ab58ab2c7a6ad22b54075d} \\
         & Treasury Vesting 3 & \texttt{0x4b4e140d1f131fdad6fb59c13af796fd194e4135} \\
         & Treasury Vesting 4 & \texttt{0x3d30b1ab88d487b0f3061f40de76845bec3f1e94} \\
         & Liq.\ Mining Staking & \texttt{0x3032ab3fa8c01d786d29dade018d7f2017918e12} \\
         & Burn Address & \texttt{0x000000000000000000000000000000000000dead} \\
        \midrule
        \multirow{2}{*}{Compound} & Reservoir & \texttt{0x2775b1c75658Be0F640272CCb8c72ac986009e38} \\
         & Timelock & \texttt{0x6d903f6003cca6255D85CcA4D3B5E5146dC33925} \\
        \midrule
        \multirow{3}{*}{Aave} & LEND--AAVE Migrator & \texttt{0x317625234562B1526Ea2FaC4030Ea499C5291de4} \\
         & Ecosystem Reserve & \texttt{0x25F2226B597E8F9514B3F68F00f494cF4f286491} \\
         & Collector & \texttt{0x464C71f6c2F760DdA6093dCB91C24c39e5d6e18c} \\
        \midrule
        \multirow{3}{*}{Nouns} & Treasury V2 & \texttt{0xb1a32FC9F9D8b2cf86C068Cae13108809547ef71} \\
         & Treasury V1 & \texttt{0x0BC3807Ec262cB779b38D65b38158acC3bfedE10} \\
         & Fork Escrow & \texttt{0x44d97D22B3d37d837cE4b22773aAd9d1566055D9} \\
        \midrule
        \multirow{2}{*}{ENS} & Token Timelock & \texttt{0xd7A029Db2585553978190dB5E85eC724Aa4dF23f} \\
         & DAO Wallet & \texttt{0xFe89cc7aBB2C4183683ab71653C4cdc9B02D44b7} \\
        \midrule
        \multirow{2}{*}{Arbitrum} & DAO Treasury & \texttt{0xF3FC178157fb3c87548bAA86F9d24BA38E649B58} \\
         & Foundation Vesting & \texttt{0x15533b77981cDa0F85c4F9a485237DF4285D6844} \\
        \bottomrule
    \end{tabular}
    \label{tab:excluded_wallets}
\end{table}

\section{On Affinity Entropy as a Decentralization Measure}\label{app:affinity_entropy}

\balance
Liu et al.~\cite{liu_re-evaluating_2025} introduce \emph{affinity entropy} to select game-theoretic equilibria that are robust to redundant strategies. Since robustness to redundancy is also central to decentralization measurement, we considered its Shannon variant as a candidate metric entropy. 

Let $X$ be finite, $p$ a probability distribution on $X$, and $K=(K_{xy})_{x,y\in X}$ a nonnegative similarity matrix with positive column sums $c(y):=\sum_{z\in X}K_{zy}$. Let $U_{xy}:=K_{xy}/c(y)$ denote its column-normalized version, so that each column $U_{\cdot y}$ is a probability distribution. The Shannon affinity entropy is $H^{\mathrm{A}}(X,K,p) := H(Up) - \sum_{y\in X} p_y\, H(U_{\cdot y}),$
where $H$ denotes Shannon entropy (natural logarithms, with $0\log 0=0$). This is equivalent to the formulation of~\cite{liu_re-evaluating_2025}, since $H(U_{\cdot y}) = \log c(y)-\sum_{x}U_{xy}\log K_{xy}$. In other words, $H^{\mathrm{A}}$ is the mutual information between $y\sim p$ and $x\sim U_{\cdot y}$.

Liu et al. show that, in the presence of exact clones, the \emph{maximizers} of affinity entropy spread equal mass across clone groups, and the maximal value matches that obtained after removing duplicates. This does not imply invariance to perfect clones in the sense of Definition~\ref{def:invariance_to_perfect_clones}, which requires the value to be unchanged for \emph{every} fixed distribution $p$.

\begin{lemma}
\label{prop:shannon-affinity-not-clone-invariant}
Shannon affinity entropy is not invariant to perfect clones in the sense of Definition~\ref{def:invariance_to_perfect_clones}.
\end{lemma}

\begin{proof}
Let $X=\{a,b\}$, $p=(3/5,2/5)$, and $K=\begin{pmatrix}1&1/2\\1/2&1\end{pmatrix}$. Both columns sum to $3/2$, so $U_{\cdot a}=(2/3,1/3)$, $U_{\cdot b}=(1/3,2/3)$, and $Up=(8/15,7/15)$, hence we get
$$H^{\mathrm{A}}(X,K,p)=H\big(\tfrac{8}{15},\tfrac{7}{15}\big)-H\big(\tfrac23,\tfrac13\big).$$

Now split $a$ into two perfect clones $a_1,a_2$ with mass $3/10$ each. The clones increase the column sums to $c(a_1)=c(a_2)=5/2$ and $c(b)=2$, giving $U_{\cdot a_i}=(2/5,2/5,1/5)$, $U_{\cdot b}=(1/4,1/4,1/2)$, and $\tilde U\tilde p=(17/50,17/50,8/25)$. Thus we have
$$H^{\mathrm{A}}(\tilde X,\tilde K,\tilde p)=H\big(\tfrac{17}{50},\tfrac{17}{50},\tfrac{8}{25}\big)-\tfrac35 H\big(\tfrac25,\tfrac25,\tfrac15\big)-\tfrac25 H\big(\tfrac14,\tfrac14,\tfrac12\big).$$

Computing both terms, we then obtain
$$H^{\mathrm{A}}(X,K,p)\approx 0.0544 \neq 0.0494 \approx H^{\mathrm{A}}(\tilde X,\tilde K,\tilde p)$$
Thus, the split changes the value.
\end{proof}

The failure stems from the normalization step: column sums $c(y)$ count clones individually, so splitting an element reshapes $U$ even though no behavior has changed. For this reason, we do not use Shannon affinity entropy as a decentralization measure.

\end{document}